\documentclass[reprint,amsmath,amssymb,aps,prb,floatfix]{revtex4-2}
\usepackage{graphicx}
\usepackage{dcolumn}
\usepackage{bm}
\usepackage{siunitx}
\usepackage[version=4]{mhchem}
\usepackage{gensymb}
\usepackage{textcomp}
\usepackage{dsfont}
\usepackage{physics}

\newcommand{\Kpt}{\mathrm{K}}
\newcommand{\Mpt}{\mathrm{M}}
\newcommand{\Xpt}{\mathrm{X}}
\newcommand{\Gpt}{\Gamma}

\newcommand{\irrep}[1]{\mathrm{#1}}
\newcommand{\Aone}{\irrep{A}_1}
\newcommand{\Atwo}{\irrep{A}_2}
\newcommand{\Bone}{\irrep{B}_1}
\newcommand{\Btwo}{\irrep{B}_2}

\newcommand{\Etwo}{\irrep{E}_2}
\newcommand{\secl}[2]{\ensuremath{\mathrm{#1}.\mathrm{#2}}}

\begin{document}

\title{Delineating the intermediate phase in the $J_1$--$J_2$ triangular-lattice antiferromagnet with easy-plane anisotropy}

\author{Zachary Touma}
\author{Zhengbang Zhou}
\author{Yong Baek Kim}
\affiliation{Department of Physics, University of Toronto, Toronto, Ontario M5S 1A7, Canada}

\begin{abstract}

The nature of the intermediate phase between the $120^\circ$ and stripe-ordered states in the spin-1/2 $J_1$--$J_2$ triangular-lattice Heisenberg antiferromagnet remains controversial. While several numerical studies have identified signatures of a U(1) Dirac spin liquid, recent large-scale density matrix renormalization group studies have found a lower-energy competing state with $120^\circ$-like correlations and possible weak magnetic order. To gain insight into the nature of the intermediate regime, we investigate its evolution under easy-plane exchange anisotropy using symmetry-resolved exact diagonalization, variational wavefunctions, and perturbation theory. By systematically tracking the low-energy spectrum from the Heisenberg to the XY limit, we find that the intermediate regime progressively narrows with increasing anisotropy, predominantly through the expansion of the stripe-ordered phase. The evolution of the low-energy excitations is quantitatively understood in terms of their distinct responses to anisotropy, governed by symmetry selection rules. Furthermore, by examining the overlaps of the exact eigenstates with the variational ground state and low-energy excitations of the U(1) Dirac spin liquid, we find that the spin-liquid characteristics remain robust throughout the intermediate regime, weakening appreciably only near the XY limit. These characteristics are lost primarily as stripe order encroaches upon the intermediate regime, rather than through a qualitative reconstruction of the low-energy spectrum within it. We also examine the polarization-resolved dynamical spin structure factor in relation to the evolution of the low-energy spectrum. Our results identify the Heisenberg limit as the most favorable setting for the Dirac spin liquid and demonstrate that easy-plane anisotropy suppresses the regime exhibiting spin-liquid characteristics primarily by stabilizing stripe order rather than by undermining the spin-liquid characteristics themselves. Although our finite-size results cannot distinguish whether the Dirac spin liquid is the true ground state or a proximate competing state, they indicate that, even in the latter scenario, the Dirac spin liquid remains a strong competitor throughout the intermediate regime.

\end{abstract}

\date{\today}
\maketitle

\section{Introduction}
\label{sec:Intro}

The search for quantum spin liquids in frustrated quantum magnets has been a central theme in condensed matter physics for several decades~\cite{balents2010}. The triangular-lattice antiferromagnet occupies a particularly important place in this endeavor, as it provided one of the earliest settings for the proposal of a resonating valence bond ground state as a quantum spin liquid~\cite{Anderson1973,Fazekas1974,Moessner2001}. Although the nearest-neighbor spin-1/2 Heisenberg antiferromagnet on the triangular lattice is now well established to exhibit $120^\circ$ magnetic order~\cite{Huse1988,Miyake1992,bernu1992,AVChubukov_1994,bernu1994,capriotti1999,White2007}, additional competing interactions can destabilize this order and potentially give rise to quantum spin liquid phases. One of the simplest models in this context is the spin-1/2 $J_1$--$J_2$ triangular-lattice antiferromagnet, where the competition between antiferromagnetic nearest-neighbor and next-nearest-neighbor exchange interactions leads to an intermediate regime separating the $120^\circ$ and stripe-ordered phases~\cite{Jolicoeur1990,lecheminant1995,Manuel1999,Kaneko2014,Li2015,Zhu2015,bauer2017}.

Despite extensive numerical investigations, the nature of this intermediate regime remains a subject of considerable debate. Early numerical studies provided evidence for the suppression of magnetic long-range order, motivating various proposals for a quantum spin liquid ground state, including both gapped and gapless spin liquids~\cite{Zhu2015,Hu2015,Saadatmand2016,saadatmand2017,iqbal2016,Hu2016,Wietek2017Chiral,Gong2017,hu2019,Jiang_2023}. More recently, density matrix renormalization group (DMRG), variational Monte Carlo (VMC), and exact diagonalization (ED) studies have provided increasingly compelling evidence for a U(1) Dirac spin liquid (DSL)~\cite{iqbal2016,hu2019,wietek2024,ma2026}. In particular, the low-energy spectrum obtained from exact diagonalization exhibits a remarkable correspondence with the symmetry quantum numbers of the low-energy excitations of the DSL, including monopoles and fermion bilinears. The identification of these excitations, together with the significant wavefunction overlaps between the exact eigenstates and the corresponding Gutzwiller-projected variational states, suggests that the DSL may provide a natural framework for understanding the low-energy physics of the intermediate regime.

The identification of these signatures, however, may not necessarily establish the DSL as the ground state in the thermodynamic limit. Recent large-scale DMRG studies have challenged the DSL interpretation~\cite{jiang2026}. They find a lower-energy state whose static and dynamical correlations resemble those of the $120^\circ$ state, with an ordered moment that is either absent or very weak, and a competing state exhibiting signatures of the DSL at a slightly higher energy. These results point to a subtle competition between the DSL and weak magnetic ordering tendencies. They also raise a more general question of whether the spin-liquid signatures observed in finite-size numerical studies are manifestations of a stable quantum spin liquid phase or reflect proximity to a competing spin liquid state. Given the small energy scales associated with this competition, distinguishing these possibilities through numerical studies of the Heisenberg model alone remains a formidable challenge.

In this work, we approach this problem from a different perspective by investigating the stability and evolution of the intermediate regime upon introducing easy-plane exchange anisotropy. Such a deformation of the Heisenberg Hamiltonian provides a controlled means of examining the robustness of the low-energy characteristics associated with the DSL while modifying the competing magnetic ordering tendencies. Previous DMRG studies of the $J_1$--$J_2$ $XXZ$ triangular-lattice antiferromagnet have found that the intermediate phase becomes progressively narrower with increasing easy-plane anisotropy and eventually gives way to a direct transition between the $120^\circ$ and stripe-ordered phases~\cite{zhu2017,gallegos2025}. While these results suggest that the isotropic Heisenberg limit is particularly favorable for the realization of a quantum spin liquid, how the characteristic low-energy excitations and wavefunctions of the putative DSL evolve with anisotropy remains largely unexplored. In particular, it is important to understand whether the narrowing of the intermediate regime is accompanied by a qualitative change in its low-energy physics or a gradual weakening of its spin-liquid characteristics.

To address these questions, we perform a systematic study of the low-energy spectrum of the spin-1/2 $J_1$--$J_2$ $XXZ$ triangular-lattice antiferromagnet on a 36-site cluster with periodic boundary conditions, covering the entire range of easy-plane anisotropy from the Heisenberg to the XY limit. The cluster accommodates the ordering wavevectors of both the $120^\circ$ and stripe-ordered phases, as well as the momenta associated with the characteristic low-energy excitations of the DSL. By resolving the low-energy eigenstates according to their symmetry quantum numbers and tracking their evolution as a function of the exchange couplings and anisotropy, we identify a set of characteristic spectral rearrangements that delineate the intermediate regime. We further develop a perturbative understanding of these spectral rearrangements by exploiting the fact that, apart from an overall rescaling of the Hamiltonian, the easy-plane anisotropy enters as a rank-two spin tensor. The resulting symmetry selection rules lead to distinct responses of the singlet and triplet excitations to anisotropy, providing a microscopic understanding of the evolution of the low-energy spectrum. We also investigate the polarization-resolved dynamical spin structure factor, which connects these selection rules to what neutron scattering measures.

An important aspect of our study is a direct comparison between the exact low-energy eigenstates and the variational wavefunctions of the U(1) DSL throughout the parameter space. In addition to the Gutzwiller-projected Dirac sea, we consider variational wavefunctions representing monopole and fermion-bilinear excitations. By employing the same set of variational wavefunctions at different values of the exchange couplings and anisotropy, we examine how the correspondence between the exact low-energy spectrum and the DSL evolves as the Hamiltonian is continuously deformed away from the Heisenberg limit. This allows us to characterize not only the extent of the intermediate regime but also the degree to which its low-energy physics is captured by the DSL description.

We find that the intermediate regime identified from the low-energy spectrum progressively narrows with increasing easy-plane anisotropy, in broad agreement with previous DMRG studies~\cite{zhu2017,gallegos2025}, and that it does so predominantly from the stripe-ordered side. This asymmetry follows from how the anisotropy acts on the Heisenberg spectrum. Apart from an overall rescaling, the easy-plane anisotropy acts on the Heisenberg model as a rank-two spin tensor, so each level responds according to the total spin $S$ it carries at the Heisenberg point. Spin-triplet levels ($S=1$) split linearly in the anisotropy, whereas spin-singlet levels ($S=0$) shift only quadratically, through their coupling to $S=2$ states. 

The two boundaries of the intermediate regime respond differently because the levels that define them are of different kinds. On the $120^\circ$ side, the boundary is marked by a crossing between a spin singlet and one member of a spin triplet. Because the triplet member shifts linearly with the anisotropy, this crossing moves already at first order, but the resulting shift remains small over the entire range of anisotropy. On the stripe side, the boundary is marked by an avoided crossing between two singlets, the ground state and a singlet of the stripe tower. Its position moves only at second order, in the direction set by which of the two singlets lowers its energy more. The stripe singlet, as a member of a magnetic tower, is strongly coupled by the anisotropy to the $S=2$ level of the same tower, whereas the ground state of the intermediate regime is only weakly coupled to the low-lying $S=2$ levels. The stripe singlet therefore descends relative to the ground state of the intermediate regime and stripe order advances steadily into the intermediate regime.

The same principle governs the wavefunctions. For a level that is a singlet at the Heisenberg point, the overlap with a fixed DSL trial state has no term linear in the anisotropy, so its leading change is quadratic. We find that the overlaps of the ED ground state and of the characteristic DSL excitations, singlets and triplets alike, change only slowly inside the intermediate regime and decrease appreciably only near the XY limit.
The DSL correspondence is therefore lost mainly where the advancing stripe order takes over the low-energy levels, rather than through a gradual deformation inside the regime, and we find no clear spectral indication of a phase transition within the remaining regime. Finally, neutron scattering sees only the triplet levels, because the spin operator acting on a singlet ground state creates $S=1$ states. Its spectrum therefore changes at linear order in anisotropy even where the DSL itself barely changes. The response at the $\Kpt$ point splits into two polarization components by an amount fixed by the anisotropy, which does not by itself signal a change of phase, whereas low-energy weight at the $\Mpt$ point tracks the approach of stripe order.

These observations suggest that the isotropic Heisenberg limit provides the most favorable conditions for the realization of the U(1) DSL. At the same time, the DSL characteristics inside the intermediate regime remain rather strong against the exchange anisotropy and weaken only near the XY limit. Our study does not, however, discriminate between different scenarios: spin liquid ground state and a competing proximate spin liquid state. For example, our results remain compatible with a scenario in which the intermediate regime is governed by a close competition between weak magnetic order and a proximate DSL. In such a scenario, the pronounced spin-liquid signatures may reflect the proximity of the ground state to a competing DSL rather than the existence of a thermodynamically stable spin liquid phase. If this is the case, our results suggest that the competition would remain strong throughout the intermediate region before it gives way to the stripe order near the XY limit. While our finite-size results do not allow us to distinguish unambiguously between these possibilities, they provide systematic constraints on the nature of the intermediate regime and the robustness of its spin-liquid characteristics against exchange anisotropy.

The rest of the paper is organized as follows. Section~\ref{sec:Model} introduces the model and the symmetry-resolved exact diagonalization. Section~\ref{sec:spectrum} identifies the two spectral events that bound the intermediate regime and follows them from the Heisenberg to the XY limit. Section~\ref{sec:Response} rewrites the anisotropy as a rank-two spin tensor and shows that the resulting selection rule accounts for their motion. Sections~\ref{sec:overlaps} and~\ref{sec:DSSF} apply the same rule to the overlaps with DSL wavefunctions and to the polarization-resolved dynamical spin structure factor. Section~\ref{sec:Discussion} discusses the implications of our results.

\begin{figure*}[!htbp]
\includegraphics[width=\textwidth]{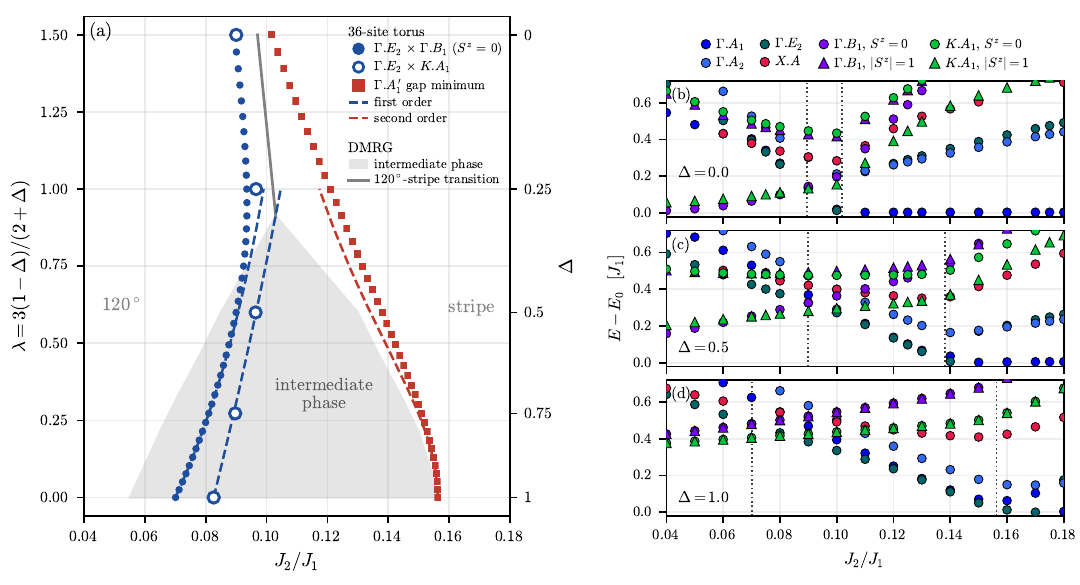}
    \caption{Spectral events of the 36-site torus and the easy-plane spectra. (a) Against $J_2$ and the strength $\lambda$ of the spin-2 part of the anisotropy [Eq.~\eqref{eq:lambda}; right axis: $\Delta$]. Filled circles: $\secl{\Gamma}{\Etwo}$ crosses the $m=0$ member of $\secl{\Gamma}{\Bone}$; open circles: the alternative crossing of $\secl{\Gamma}{\Etwo}$ with the $\secl{K}{\Aone}$ tower triplet; squares: minimum of the $\secl{\Gamma}{\Aone}'$ gap, where the ground state and $\secl{\Gamma}{\Aone}'$ exchange character. Dashed lines: first-order ($120^\circ$ side) and second-order (stripe side) perturbation theory for the two markers. Gray shows the intermediate region and the direct $120^\circ$--stripe boundary from DMRG. The easy-plane scans are from Ref.~\cite{zhu2017}, as tabulated in Ref.~\cite{gallegos2025}, which also reports the Heisenberg-limit estimates. (b)--(d) Low-energy spectrum relative to the ground state at $\Delta=0$, $0.5$ and $1$. Color identifies the irrep sector, and marker shape identifies $|S^z|$ (circle $0$, triangle $1$). Dotted lines: the filled-circle and square events of (a).}
    \label{fig:phase}
\end{figure*}

\section{Model and symmetry-resolved exact diagonalization}
\label{sec:Model}

\subsection{Model and parameter regime}
We consider the spin-$1/2$ $J_1$--$J_2$ XXZ antiferromagnet on the triangular lattice, described by the Hamiltonian
\begin{equation}
    \begin{split}
    H = &\sum_{\langle ij\rangle} J_1\left[S^x_iS^x_j+S^y_iS^y_j+\Delta\,S^z_iS^z_j\right] +  
    \\ &\sum_{\langle \langle ij\rangle\rangle} J_2\left[S^x_iS^x_j+S^y_iS^y_j+\Delta\,S^z_iS^z_j\right],
    \end{split}
    \label{eq:H}
\end{equation}
where $\langle ij\rangle$ and $\langle\langle ij\rangle\rangle$ denote nearest-neighbor and next-nearest-neighbor bonds, respectively. The parameter $\Delta$ controls the exchange anisotropy, with $\Delta=1$ corresponding to the SU(2)-symmetric Heisenberg model and $\Delta=0$ to the XY model. In this work, we focus on the easy-plane regime, $0\leq\Delta\leq1$, and consider the range $0\leq J_2/J_1\leq0.2$, which encompasses the competition between the $120^\circ$ and stripe-ordered phases and the intermediate regime separating them near the Heisenberg limit. Numerical values of $J_2$ below are given in units of $J_1$.

\subsection{Symmetry-resolved exact diagonalization}
We perform exact diagonalization on a $6 \times 6$ triangular-lattice cluster with periodic boundary conditions. The choice of this 36-site cluster is particularly important for the present study. In addition to preserving the full $C_{6v}$ point-group symmetry of the triangular lattice, the cluster accommodates both the $\Kpt$ and $\Mpt$ points of the Brillouin zone, corresponding to the ordering wavevectors of the $120^\circ$ and stripe-ordered phases, respectively. It also accommodates the $\Xpt=\Kpt /2$ points, which are associated with characteristic spin-singlet monopole excitations of the U(1) DSL and are relevant to competing valence-bond ordering tendencies~\cite{Song2019Natcomm,wietek2024}. These momenta let us track the magnetic towers and the DSL excitations on the same torus as the anisotropy changes.

Our analysis follows individual levels as the anisotropy is switched on, so each level needs labels that remain valid for all $\Delta$. We obtain the low-energy eigenstates with the Lanczos algorithm~\cite{lanczos1950,cullum1985}, using lattice translations, point-group symmetries, and conservation of the total magnetization $S^z_{\mathrm{tot}}=\sum_i S^z_i$, all of which hold for every $\Delta$. Each eigenstate therefore carries a momentum $\mathbf{k}$, an irreducible representation of the little group of $\mathbf{k}$, and the eigenvalue $m$ of $S^z_{\mathrm{tot}}$. We use the labels $\Aone$, $\Atwo$, $\Bone$, $\Btwo$, $\mathrm{E}_1$, and $\Etwo$ of $C_{6v}$ at $\Gpt$ and the corresponding little-group labels at $\Kpt$, $\Mpt$, and $\Xpt$, and write a level as, e.g., $\secl{K}{\Aone}$ or $\secl{\Gamma}{\Etwo}$; conventions are given in Appendix~\ref{app:spectra}. A $\pi$ rotation about the $x$ axis maps $m\to-m$, so levels with $\pm m$ are degenerate and we quote $|m|$.

One further label comes from the Heisenberg point. At $\Delta=1$ the Hamiltonian is invariant under global SU(2) rotations generated by $\mathbf{S}_{\mathrm{tot}}=\sum_i\mathbf{S}_i$, so each level has a total spin $S$, defined by $\mathbf{S}_{\mathrm{tot}}^2=S(S+1)$, and forms a multiplet of $2S+1$ degenerate states with $m=-S,\dots,S$. A singlet ($S=0$) is a single state, and a triplet ($S=1$) consists of three states with $m=0,\pm1$. For $\Delta<1$, $S$ is no longer conserved and each multiplet splits into branches of different $|m|$. Since every level evolves continuously from a Heisenberg multiplet, we keep its $S$ as a label and continue to call it a singlet or triplet. Section~\ref{sec:response} shows that this label determines how strongly the anisotropy moves a level.

We systematically compute the low-energy spectra in the relevant symmetry sectors over a grid of exchange couplings and anisotropy, with increments of 0.01 in $J_2/J_1$. Calculations are primarily performed in the $m=0$ and $m=1$ sectors, supplemented by calculations in sectors with larger $m$, up to $m=4$, at selected points. At $\Delta=1$, we identify $S$ from the multiplet degeneracy across the $m$ sectors. Our results for the ground-state energies and low-energy spectra at the Heisenberg point are consistent with previous exact diagonalization studies~\cite{bernu1992,wietek2024}.

Although the 36-site cluster is well-suited to this study, we emphasize that the identification of characteristic low-energy states on a single cluster does not establish the presence or absence of spontaneous symmetry breaking in the thermodynamic limit. We therefore use the spectral rearrangements below as finite-size diagnostics of the competition.

\section{Low-energy spectrum and boundaries of the intermediate regime}
\label{sec:spectrum}

The low-lying levels in Fig.~\ref{fig:phase}(b)--(d) show how the competition changes across the intermediate regime. At the Heisenberg point and small $J_2$, the $m=1$ members of the $120^\circ$ tower at $\secl{K}{\Aone}$ and $\secl{\Gamma}{\Bone}$ lie well below the first singlet. As $J_2$ increases, the $\secl{\Gamma}{\Etwo}$, $\secl{\Gamma}{\Aone}'$, and $\secl{\Gamma}{\Atwo}$ singlets descend through the triplet levels. Below $\Delta=1$, each triplet splits into its $m=0$ and $|m|=1$ branches. At the XY point the first non-tower singlet lies above the $|m|=2$ tower levels on the $120^\circ$ side. These changes let us trace the levels that compete with each magnetic tower. Appendix~\ref{app:spectra} collects all computed levels below $1.1J_1$ for the five values of $\Delta$.

We use two spectral events in Fig.~\ref{fig:phase}(a) to mark the range over which neither magnetic tower alone accounts for the lowest levels. On the $120^\circ$ side, the descending $\secl{\Gamma}{\Etwo}$ singlet crosses the $m=0$ member of $\secl{\Gamma}{\Bone}$ (filled circles). For $\Delta<1$ the ordered moments are confined to the $xy$ plane, and the planar $120^\circ$ state has two vector chiralities, the two senses in which the spins rotate from one sublattice to the next; on a finite cluster these combine into an even and an odd state, $\secl{\Gamma}{\Aone}\oplus\secl{\Gamma}{\Bone}$, in the $m=0$ sector~\cite{momoi1994} (see Fig.~\ref{fig:towers}). The crossing thus compares two levels of the same $m=0$ sector, the singlet with the chirality partner of the ground state. Below $\Delta=1$ the $|m|=1$ levels of the tower lie at the rotor energy $1/(2\chi_{zz}N)$, which is set by the cluster size, whereas the chirality partner becomes degenerate with the ground state in the ordered phase. Open circles show the alternative crossing with the $|m|=1$ member of the $\secl{K}{\Aone}$ tower triplet, beyond which the lowest excitation is no longer a level of the $120^\circ$ tower. It follows the same course at slightly larger $J_2$. The two crossings are $0.013$ apart at the Heisenberg point and within $0.001$ of each other at the XY point, so either choice gives the same picture.

On the stripe side, the minimum of the $\secl{\Gamma}{\Aone}'$ gap marks the avoided crossing between the two lowest $\secl{\Gamma}{\Aone}$ levels (squares). The states exchange character at the minimum, and beyond it the lowest $\secl{\Gamma}{\Aone}$ state belongs to the stripe tower. The equal-time structure factor changes near the same point, tying the avoided crossing to the onset of stripe correlations (Appendix~\ref{app:Sq}). The nearby crossing where the $\secl{\Gamma}{\Etwo}$ stripe partner becomes the ground state provides a second marker of stripe order.

By $\Delta=0.5$, both markers have moved inward by about $0.02$ in $J_2$. The narrowing at stronger anisotropy comes predominantly from the stripe side. Over the full range, the $120^\circ$-side crossing moves from $J_2=0.070$ at $\Delta=1$ to at most $0.093$. The $\secl{\Gamma}{\Aone}'$ minimum moves steadily from $0.156$ to $0.102$, and the $\secl{\Gamma}{\Etwo}$ ground-state crossing follows it from $0.17$ to $0.108$. At the XY point the two edge markers are $0.012$ apart, comparable to the finite-size rounding of the stripe transition on the torus. The resulting sharp rearrangement of the two magnetic towers is consistent with the direct transition found in DMRG at strong easy-plane anisotropy~\cite{gallegos2025,zhu2017}. Three features of these spectra call for an explanation. Every triplet splits into its $m=0$ and $|m|=1$ branches as soon as $\Delta<1$, while the singlets barely move. The $120^\circ$-side marker moves first but only modestly, whereas the stripe-side marker starts slowly and keeps moving. As a result, the intermediate window narrows mainly from the stripe side. All three features follow from how the anisotropy acts on the Heisenberg spin multiplets, which we now make explicit.

\section{Reading the spectrum from the Heisenberg multiplets}
\label{sec:Response}\label{sec:response}

Each edge marker in Sec.~\ref{sec:spectrum} is a crossing or an avoided crossing of two levels, so its motion depends only on how the anisotropy shifts the two levels involved. Every level in Fig.~\ref{fig:phase} comes from a multiplet of the Heisenberg model, so we classify the spectrum by its content at $\Delta=1$. This is where the two edges differ: on the $120^\circ$ side a triplet branch crosses a singlet, while on the stripe side two singlets exchange character. To see what this implies, we define the Heisenberg Hamiltonian $H_1=H(\Delta=1)$ and the operator
$Q=\sum_{ij}J_{ij} \left( S_i^zS_j^z-\frac{1}{3}\mathbf{S}_i\cdot\mathbf{S}_j \right)$,
where the sum runs over the nearest-neighbor and next-nearest-neighbor bonds, with $J_{ij}=J_1$ and $J_2$, respectively. The operator $Q$ is proportional to the zero-component of a rank-two spherical tensor under spin rotations. The XXZ Hamiltonian in Eq.~(\ref{eq:H}) can then be written exactly as
\begin{equation}
H(\Delta)=\frac{2+\Delta}{3}\Big[H_1-\lambda Q\Big],\qquad \lambda=\frac{3(1-\Delta)}{2+\Delta}.
\label{eq:lambda}
\end{equation}

For an eigenstate $|n\rangle$ of the Heisenberg Hamiltonian with energy $E_n^{(0)}$, the rescaled energy $\widetilde E_n=3E_n/(2+\Delta)$ is
\begin{equation}
\begin{split}
\widetilde E_n={}&E_n^{(0)}-\lambda\langle n|Q|n\rangle\\
&-\lambda^2\sum_{\ell\ne n}
 \frac{|\langle\ell|Q|n\rangle|^2}{E_\ell^{(0)}-E_n^{(0)}}+O(\lambda^3).
\end{split}
\label{eq:pt}
\end{equation}
The intermediate states $|\ell\rangle$ are eigenstates of $H_1$. This expression applies to isolated levels within each symmetry sector.

For a Heisenberg multiplet with total spin $S$ and magnetization $m$, the Wigner--Eckart theorem~\cite{varshalovich1988} gives
\begin{equation}
\langle n;S,m|Q|n;S,m\rangle=q_{n,S}\left[3m^2-S(S+1)\right],
\label{eq:we}
\end{equation}
where $q_{n,S}$ is independent of $m$. The diagonal matrix element vanishes for a singlet, so its leading energy correction is quadratic and comes exclusively from intermediate states with $S=2$. For a triplet, the $m=0$ member shifts by $2\lambda q_{n,1}$ and the $m=\pm1$ members shift by $-\lambda q_{n,1}$, leaving the center of the rescaled multiplet fixed to first order.

\begin{figure}[!htbp]
    \centering
    \includegraphics[width=\linewidth]{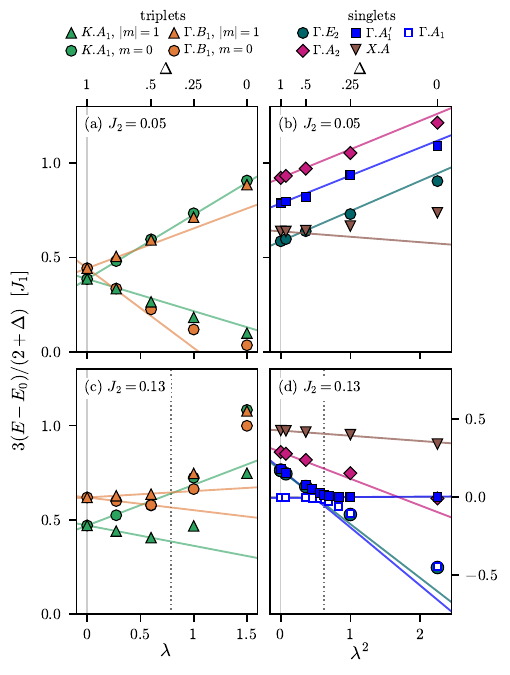}
    \caption{Response of the low-lying levels to the anisotropy at $J_2=0.05$ (top) and $J_2=0.13$ (bottom). Energies are rescaled by $3/(2+\Delta)$ and measured from the lowest $\secl{\Gamma}{\Aone}$ level; the upper axes give $\Delta$. (a), (c) $\secl{K}{\Aone}$ and $\secl{\Gamma}{\Bone}$ triplets against $\lambda$, with $m=0$ (circles) and $|m|=1$ (triangles). Lines: first-order prediction $-q\lambda(3m^2-2)$. (b), (d) Singlets against $\lambda^2$. Lines: second-order prediction from Eq.~(\ref{eq:pt}). In (b), $\secl{\Gamma}{\Aone}'$ is followed through its avoided crossing with an $S=2$ level at $\Delta\le0.25$. In (d), energies are measured from the continuation of the Heisenberg ground state; filled and open squares are the upper and lower of the two lowest $\secl{\Gamma}{\Aone}$ levels, which exchange character at the avoided crossing. Dotted lines: $\Delta=0.38$, where the stripe-side marker of Fig.~\ref{fig:phase}(a) passes $J_2=0.13$.}
    \label{fig:response}
\end{figure}

At $J_2=0.05$, deep on the $120^\circ$ side, the tower gives a direct check of the predicted triplet splitting [Fig.~\ref{fig:response}(a)]. For the $\secl{K}{\Aone}$ triplet the $m=\pm1$ branches move down and the $m=0$ branch moves up. The $\secl{\Gamma}{\Bone}$ triplet does the reverse. The lines are fixed by Heisenberg expectation values of $Q$ without adjustable parameters. The $\secl{K}{\Aone}$ splitting is within $5\%$ of the first-order prediction $3q_K(1-\Delta)$ over the full range, where $q_K=q_{n,1}$ for this triplet. The descending $|m|=1$ states become the low-lying rotor excitations of the planar $120^\circ$ state. The $\secl{\Gamma}{\Bone}$ branches follow the first-order prediction down to $\Delta=0.75$, after which the $m=0$ branch approaches the ground state as its opposite-chirality partner.

The accompanying singlet shifts at the same $J_2$ test the second-order prediction [Fig.~\ref{fig:response}(b)]. We obtain the quadratic coefficients from the ED energies at $\Delta=0.995$, $0.99$, and $0.98$. The $\secl{\Gamma}{\Aone}'$ singlet follows the quadratic prediction until it meets the $S=2$, $m=0$ tower state. The two avoid each other between $\Delta=0.5$ and $0.25$. Following the singlet character through the avoided crossing brings it back onto the predicted curve. The ground state gains more energy at second order than the excited singlets, so the rescaled singlet gaps increase by about $0.15\lambda^2$. The $\secl{X}{\mathrm{A}}$ singlet is the exception: it gains about as much as the ground state, so its gap stays nearly constant down to $\Delta=0.5$. The low $S=2$ member of the $120^\circ$ tower is the closest intermediate state contributing to the ground-state shift.

The two spectral events in Fig.~\ref{fig:phase}(a) probe different terms in Eq.~\eqref{eq:pt}. On the $120^\circ$ side, the triplet branch gives the crossing its initial linear motion. Perturbation theory gives an initial slope $d(J_2/J_1)/d\lambda\simeq0.046$, consistent with the shift toward larger $J_2/J_1$.

At the stripe edge, both states at the avoided crossing are Heisenberg-point singlets, so the leading shift of the gap minimum is quadratic in $\lambda$ [Fig.~\ref{fig:response}(d)]. Its direction is set by which of the two singlets gains more energy at second order. By Eq.~\eqref{eq:pt}, a singlet couples to the anisotropy only through $S=2$, $m=0$ states, so the gain is largest for a singlet with a low-lying $S=2$ level that $Q$ connects strongly. A member of a magnetic tower has such a level within its own tower, only $\simeq S(S+1)/2I$ above it, where $I\propto N\chi$ is the moment of inertia of the tower and the gap closes as $1/N$~\cite{bernu1992,lecheminant1995}. For an ordered state, $Q$ measures the orientation of the order relative to the anisotropy axis, so its matrix elements within the tower are large. This is already visible at $J_2=0.05$, where the $120^\circ$ ground state gains more energy than the excited singlets [Fig.~\ref{fig:response}(b)]. The stripe-tower singlet therefore gains more than the intermediate-regime singlet it competes with. At $J_2=0.13$, for example, the coefficient of $\lambda^2$ in Eq.~(\ref{eq:pt}) is $0.75$ for the stripe-like $\secl{\Gamma}{\Aone}'$ level and $0.38$ for the ground state. The low-lying $S=2$ levels are the same for both, $1.1$ to $1.4J_1$ above the ground state. The difference lies in the matrix elements: $|\langle\ell|Q|n\rangle|^2=0.24$ for $\secl{\Gamma}{\Aone}'$ with its main $S=2$ partner, against at most $0.02$ for the ground state, which is only weakly connected by $Q$ to these levels. The stripe-like level descends relative to the intermediate one, and the avoided crossing moves to smaller $J_2$.

The second-order prediction reproduces the position of the $\secl{\Gamma}{\Aone}'$ gap minimum to within about $0.005$ in $J_2/J_1$ over the full range of anisotropy [Fig.~\ref{fig:phase}(a)]. The $\secl{\Gamma}{\Etwo}$ stripe partner descends at nearly the same rate as the stripe-like $\secl{\Gamma}{\Aone}$ level [Fig.~\ref{fig:response}(d)], as expected for two members of the same tower, so its crossing moves with the gap minimum. Unlike the $120^\circ$ edge, whose motion is set by the linear term of a single triplet branch, the stripe edge has no first-order term to compete with, and the second-order term favors the stripe tower at every $\Delta$. Stripe order therefore keeps cutting into the intermediate window as the anisotropy grows, which is why the window narrows predominantly from the stripe side. The same rank-two operator also constrains the change in the eigenstates, which we probe through the overlaps.

\section{Dirac spin liquid overlaps under easy-plane anisotropy}
\label{sec:overlaps}

\begin{figure*}[!htbp]
    \centering
    \includegraphics[width=\linewidth]{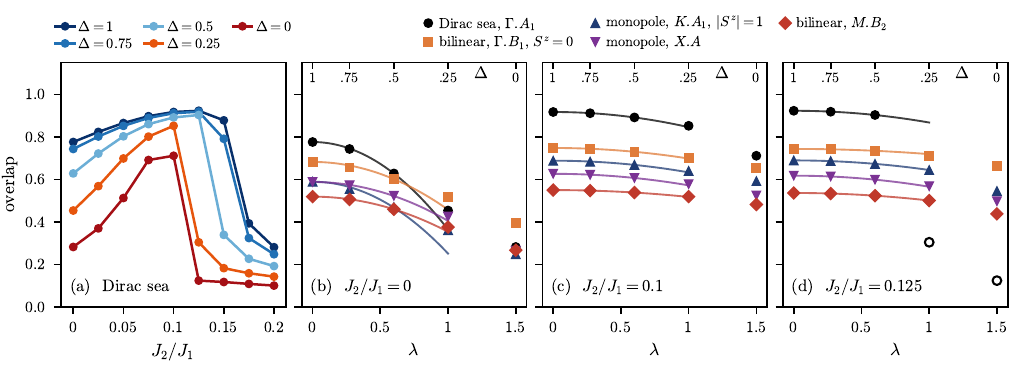}
    \caption{Overlaps of the exact levels with the Dirac spin liquid trial states, which have no adjustable parameter and are the same at every $(J_2,\Delta)$. (a) Projected Dirac sea with the lowest $\secl{\Gamma}{\Aone}$ level against $J_2$. (b)--(d) The five trial families against $\lambda$ at $J_2/J_1=0$, $0.1$ and $0.125$ (upper axes: $\Delta$). Curves: $o(0)(1-a\lambda^2)$ fitted to $\Delta\ge0.5$. Open circles in (d): past the stripe-side marker, where the lowest $\secl{\Gamma}{\Aone}$ level belongs to the stripe tower.}
    \label{fig:overlap_lambda}
\end{figure*}

The advancing stripe edge sets the range of $J_2$ over which the intermediate states remain at low energy. The wavefunction overlaps tell us how those states change as that range shrinks. At the Heisenberg point, Wietek \textit{et al.}~\cite{wietek2024} showed on the same cluster that QED$_3$, the low-energy theory of the U(1) DSL~\cite{Hermele2005,Song2019Natcomm,song2019}, organizes the low-lying levels across many symmetry sectors: the ground state matches the projected Dirac sea, and excited levels match monopoles and fermion bilinears from a single parton construction. We use these fixed trial states to follow the assignments through the deformation and to locate where the correspondence is lost.

We follow the construction of Ref.~\cite{wietek2024}. All trial states start from the $\pi$-flux mean-field ansatz, with $\pi$ flux through up triangles and zero flux through down triangles, and are Gutzwiller projected onto one spinon per site. On the 36-site torus we use the centered twisted boundary conditions of Ref.~\cite{wietek2024}. Filling the lower spinon band and taking the real part of the projected state gives the DSL vacuum, which we compare with the lowest $\secl{\Gamma}{\Aone}$ level. Monopoles are obtained by inserting an additional $\pm2\pi$ of emergent gauge flux, spread uniformly over the plaquettes. The resulting tight-binding model has two zero modes per spin species. Filling all negative-energy states and placing two spinons in the four zero modes gives three singlet states and one triplet for each sign of the flux. After projection, the six singlet monopoles are compared with the lowest $\secl{X}{\mathrm{A}}$ singlet, and the triplet monopoles with the $\secl{K}{\Aone}$ triplet. Fermion bilinears are neutral excitations with no added flux: a spinon is moved from the lower to the upper band at one of the six momenta nearest the Dirac nodes. Keeping the momentum gives states at $\Gpt$, and moving to the other valley gives states at $\Mpt$. The 24 projected $m=0$ bilinears at $\Gpt$ and $\Mpt$ are compared with both the $\secl{\Gamma}{\Bone}$ triplet and the $\secl{M}{\Btwo}$ singlet in Fig.~\ref{fig:Dirac_ex}(c,d). The $\secl{X}{\mathrm{A}}$ monopole also has the lattice quantum numbers of a state in the proposed 12-site valence-bond-solid tower, which makes it a relevant channel for competing bond order~\cite{wietek2024}.

For each excitation family, the trial subspace $\mathcal B$ is the span of its Gutzwiller-projected states. Following Ref.~\cite{wietek2024}, we orthonormalize these states after projection, which gives a basis $\{|\phi_\alpha\rangle\}$ of $\mathcal B$ and the projector
\begin{equation}
\Pi_{\mathcal B}=\sum_\alpha|\phi_\alpha\rangle\langle\phi_\alpha|.
\label{eq:projector}
\end{equation}
The overlap of an ED eigenstate $|n(\lambda)\rangle$ with the family is
\begin{equation}
o_{n,\mathcal B}^2=\big\|\Pi_{\mathcal B}|n(\lambda)\rangle\big\|^2=\sum_\alpha|\langle\phi_\alpha|n(\lambda)\rangle|^2,
\label{eq:overlap-def}
\end{equation}
the total weight of the ED state in $\mathcal B$, which does not depend on the basis chosen for $\mathcal B$. It equals one if $|n(\lambda)\rangle$ lies in $\mathcal B$ and zero if it is orthogonal to $\mathcal B$. For the vacuum, $\mathcal B$ contains only the projected Dirac sea $|\phi\rangle$, and the overlap reduces to $o_{n,\mathcal B}=|\langle\phi|n(\lambda)\rangle|$. 

We resolve the trial states into the symmetry sector of each ED level. Because each family spans a symmetry-invariant subspace, this gives the same overlaps as the full-Hilbert-space evaluation of Ref.~\cite{wietek2024} (Appendix~\ref{app:dsl-overlaps}). We use the same trial wavefunctions throughout the $(J_2,\Delta)$ plane, so the change in overlap reflects the evolution of the ED state. Appendix~\ref{app:dsl-overlaps} gives the construction.

The singlet overlaps obey the same Heisenberg-point principle that fixes the energy shifts in Sec.~\ref{sec:response}. Gutzwiller projection commutes with global spin rotations, so each projected state keeps the total spin of its unprojected parent. The Dirac sea and the singlet monopoles are singlets, and a single particle--hole bilinear has $S\le1$, so none of the trial subspaces has an $S=2$ component. To first order in $\lambda$, an isolated Heisenberg singlet $|n\rangle$ evolves as
\begin{equation}
|n(\lambda)\rangle=|n\rangle+\lambda\sum_{\ell\neq n}\frac{\langle\ell|Q|n\rangle}{E_\ell^{(0)}-E_n^{(0)}}\,|\ell\rangle+O(\lambda^2).
\label{eq:singlet-first-order}
\end{equation}
Because $Q$ is the zero component of a rank-two tensor, $\langle\ell|Q|n\rangle$ vanishes unless $|\ell\rangle$ has $S=2$ and $m=0$. Since $\mathcal B$ has no $S=2$ component, $\Pi_{\mathcal B}$ annihilates every $S=2$ state, so $\Pi_{\mathcal B}|n(\lambda)\rangle=\Pi_{\mathcal B}|n\rangle+O(\lambda^2)$. The term linear in $\lambda$ therefore drops out of Eq.~\eqref{eq:overlap-def}, and the squared overlap changes as
\begin{equation}
o_{n,\mathcal B}^2(\lambda)
=o_{n,\mathcal B}^2(0)+c_{n,\mathcal B}\lambda^2+O(\lambda^3).
\label{eq:overlap-response}
\end{equation}
The coefficient $c_{n,\mathcal B}$ is given in Eq.~\eqref{eq:dsl-overlap-curvature}. If the overlap at $\lambda=0$ is nonzero, the plotted overlap also changes quadratically to leading order. The argument uses only the total spin of the ED level and of the trial states, so it holds for any fixed trial subspace without an $S=2$ component. It is the wavefunction counterpart of the quadratic singlet energy shifts in Fig.~\ref{fig:response}(b). Triplets behave differently: $Q$ connects a triplet to other $S=1$ states, which can overlap a triplet trial subspace, so triplet overlaps can change linearly in $\lambda$.

Inside the intermediate window, easy-plane anisotropy barely changes the DSL character of the ground state. At the Heisenberg point, the Dirac-sea overlap with the lowest $\secl{\Gamma}{\Aone}$ level rises from 0.78 at $J_2=0$ to 0.92 at $J_2=0.125$ [Fig.~\ref{fig:overlap_lambda}(a)], in agreement with Ref.~\cite{wietek2024}. The maximum stays at $J_2=0.125$ down to $\Delta=0.5$, with height 0.92 at $\Delta=0.75$ and 0.90 at $\Delta=0.5$. This is the behavior Eq.~\eqref{eq:overlap-response} leads one to expect: with no linear term, a singlet that is well described by the Dirac sea at $\Delta=1$ remains so over a wide range of anisotropy.

The excitations show that it is the QED$_3$ organization of the spectrum as a whole, not only the ground state, that survives the anisotropy [Fig.~\ref{fig:Dirac_ex}]. At $J_2=0.1$, every overlap in Figs.~\ref{fig:overlap_lambda}(a)  and~\ref{fig:Dirac_ex} stays within 2--3\% of its Heisenberg value at $\Delta=0.5$ and within 6--8\% at $\Delta=0.25$, and falls by 12--23\% only at the XY point. The triplet monopole and bilinear drift just as slowly, even though the selection rule allows them to change linearly in $\lambda$. Their stability therefore reflects the states themselves rather than a symmetry constraint.

The DSL correspondence is lost instead where the stripe tower takes over the lowest $\secl{\Gamma}{\Aone}$ level at the avoided crossing of Sec.~\ref{sec:spectrum}. This mechanism already operates at $\Delta=1$: beyond the $\secl{\Gamma}{\Aone}'$ gap minimum, the Dirac-sea overlap falls to 0.39 at $J_2=0.175$. Anisotropy moves the gap minimum to smaller $J_2$ (Sec.~\ref{sec:response}), carrying the region of low overlap with it. The maximum of the Dirac-sea overlap falls to 0.85 at $\Delta=0.25$ and to 0.71 at the XY point, where it has moved to $J_2=0.10$. The peak shrinks mainly because the stripe edge cuts into it, not because the vacuum deforms.

The fixed-$J_2$ cuts in Fig.~\ref{fig:overlap_lambda}(b)-(d) separate the two effects. Near the Heisenberg point, the Dirac-sea and singlet-monopole overlaps change slowly, as Eq.~\eqref{eq:overlap-response} requires. At $J_2=0.125$, the Dirac-sea overlap instead drops sharply once the stripe edge passes the cut. Deep on the $120^\circ$ side, at $J_2=0$, the vacuum overlap falls steadily from 0.78 to 0.28 between the Heisenberg and XY points. Its sizeable value at $\Delta=1$ in this ordered regime shows that the vacuum overlap alone cannot identify the DSL, which is why the excitation overlaps carry the stronger test. Together, the overlaps show that easy-plane anisotropy narrows the window from the stripe side, while the DSL assignments of the levels that remain at low energy stay recognizable.

\section{Polarization-resolved dynamical spin structure factor}
\label{sec:DSSF}\label{sec:dssf}

\begin{figure*}[!htbp]
    \centering
    \includegraphics[width=\linewidth]{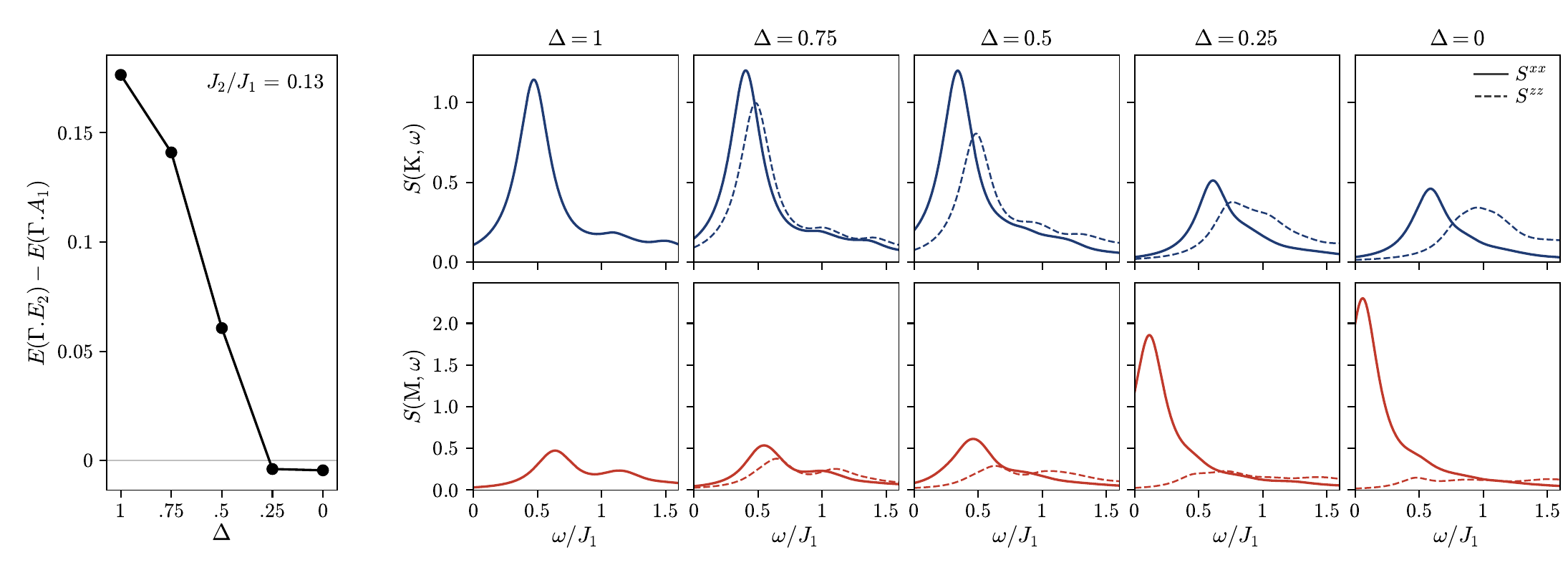}
    \caption{Dynamical structure factor against anisotropy at $J_2=0.13$. Left: energy difference $E(\secl{\Gamma}{\Etwo})-E(\secl{\Gamma}{\Aone})$ against $\Delta$. Right: $S(\mathbf q,\omega)$ of the lowest $\secl{\Gamma}{\Aone}$ state at $\Kpt$ (top) and $\Mpt$ (bottom) for $\Delta=1$ to $0$, $S^{xx}$ (solid) and $S^{zz}$ (dashed), per site, Lorentzian broadening $\eta=0.15J_1$. For $\Delta\le0.25$ the stripe partner has become the ground state and the lowest $\secl{\Gamma}{\Aone}$ level is the other member of the stripe pair.}
    \label{fig:dssf_aniso}
\end{figure*}

Neutron scattering probes a different part of the spectrum from the overlaps of Sec.~\ref{sec:overlaps}. The spin operator $S^\alpha_{\mathbf q}$ is a rank-one tensor, so acting on the singlet $|0\rangle$ at $\Delta=1$ it reaches only $S=1$ states. The dynamical spin structure factor therefore sees the Heisenberg triplets, among them the $\secl{K}{\Aone}$ triplet monopole and the $\secl{\Gamma}{\Bone}$ bilinear, but none of the singlets, such as the Dirac sea and the $\secl{X}{\mathrm{A}}$ monopoles, that carry most of the evidence in Sec.~\ref{sec:overlaps}. By Sec.~\ref{sec:response}, triplets shift at first order in $\lambda$, whereas singlets shift only at second order. Under easy-plane anisotropy, the measured spectrum therefore changes at linear order while the DSL state itself changes much more slowly. 

Below $\Delta=1$, $S^{zz}$ selects the $m=0$ branch of each triplet and $S^{xx}=S^{yy}$ the $|m|=1$ branches. Resolving the response by spin component, which we refer to as polarization resolution, therefore separates the rank-two splitting directly. Below $\Delta=1$, spin-flip symmetry keeps the singlet-derived levels exactly invisible: $S^z_{\mathbf q}$ is odd under the $\pi$ rotation about the $x$ axis and reaches only $m=0$ levels evolving from odd $S$, while $S^\pm_{\mathbf q}$ reach only $|m|=1$ levels, which contain no singlets. Levels evolving from $S=2$ and $S=3$ acquire intensity only at order $\lambda^2$.

We compute
\begin{equation}
S^{\alpha\alpha}(\mathbf q,\omega)=\frac{1}{N}\sum_n
 |\langle n|S^\alpha_{\mathbf q}|0\rangle|^2
 \delta(\omega-E_n+E_0),
\label{eq:dssf}
\end{equation}
where $S^\alpha_{\mathbf q}=\sum_j e^{i\mathbf q\cdot\mathbf r_j}S_j^\alpha$, $N$ is the number of sites, and $|0\rangle$ is the lowest $\secl{\Gamma}{\Aone}$ level, of energy $E_0$. We use the continued-fraction Lanczos method~\cite{Gagliano1987} with Lorentzian broadening $\eta=0.15J_1$. At $\Delta=1$, spin-rotation symmetry makes the components coincide pole by pole. We follow a cut at $J_2=0.13$, which lies inside the intermediate regime at the Heisenberg point and is crossed by the stripe edge within the range of $\Delta$ studied. We keep $|0\rangle$ in the $\secl{\Gamma}{\Aone}$ sector throughout, so that the selection rules stay fixed along the cut. For $\Delta\leq0.25$, the $\secl{\Gamma}{\Etwo}$ stripe partner lies below it [Fig.~\ref{fig:dssf_aniso}, left].

\begin{figure}[!htbp]
    \centering
    \includegraphics[width=\linewidth]{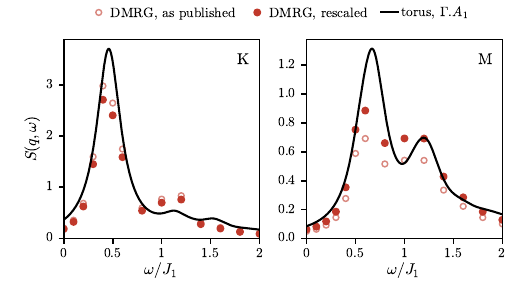}
    \caption{Spin-summed dynamical spin structure factor per site for the 36-site torus $\secl{\Gamma}{\Aone}$ state and the lower-energy state of Ref.~\cite{jiang2026} at $J_2=0.12$ and $\Delta=1$, with $\eta=0.15J_1$. Open symbols show the published dynamical DMRG data, and filled symbols show the data rescaled to the DMRG equal-time structure factor.}
    \label{fig:dssf_dmrg}
\end{figure}

The Heisenberg-point response already shows why the structure factor alone cannot settle the nature of the intermediate regime. Previous calculations examined it across this regime~\cite{ferrari2019,Tang2022,Drescher2023,sherman2023,jiang2026,kovalska2026}. At $J_2=0.12$, the ED spectrum of the $\secl{\Gamma}{\Aone}$ state agrees closely at $\Kpt$ and qualitatively at $\Mpt$ with that of the lower-energy cylinder state of Ref.~\cite{jiang2026} [Fig.~\ref{fig:dssf_dmrg}]. We average the cylinder response over its three inequivalent $\Mpt$ points, which are equivalent on the torus. Jiang \textit{et al.} found a dominant low-energy peak at $\Kpt$ and suppressed low-energy weight at $\Mpt$ in that state, which they interpreted as qualitatively similar to the $120^\circ$ state, leaving open whether it is weakly ordered. The torus state that reproduces this response has a Dirac-sea overlap above 0.9 and the QED$_3$ organization of Sec.~\ref{sec:overlaps}. The two readings are compatible because the dominant level at $\Kpt$, the $\secl{K}{\Aone}$ triplet, is both the lowest triplet of the $120^\circ$ tower and the QED$_3$ triplet monopole, which carries the quantum numbers of the $120^\circ$ order parameter~\cite{Song2019Natcomm,song2019}. A structure factor dominated by $\Kpt$ is therefore expected in either description, and the levels that distinguish them are singlets, invisible to neutrons.

Under anisotropy, the $\Kpt$ peak splits as Sec.~\ref{sec:response} predicts [Figs.~\ref{fig:response}(c) and~\ref{fig:dssf_aniso}]. The $S^{zz}$ peak moves up with the $m=0$ branch of the $\secl{K}{\Aone}$ triplet, while the $S^{xx}$ peak moves down with the $|m|=1$ branches. To leading order, the separation is $3q_K(1-\Delta)$, with $q_K$ obtained from the Heisenberg eigenstate at $J_2=0.13$ through Eq.~\eqref{eq:we}. For the exact levels it is $0.08J_1$ at $\Delta=0.75$ and $0.14J_1$ at $\Delta=0.5$, approximately linear in $1-\Delta$. The splitting is fixed by a Heisenberg-point property of the triplet and involves no information about the singlet sector. It reflects how the anisotropy acts on a triplet rather than a change of phase, and a weakly ordered state would show it equally.

The $\Mpt$ channel responds instead to the stripe edge. Low-energy weight at $\Mpt$ builds gradually along the cut and then rises sharply between $\Delta=0.5$ and $\Delta=0.25$, the interval in which the $\secl{\Gamma}{\Etwo}$ stripe partner drops below $|0\rangle$ [Fig.~\ref{fig:dssf_aniso}, left]. This is the dynamical counterpart of the drop in Dirac-sea overlap where the stripe edge passes a fixed cut (Sec.~\ref{sec:overlaps}). Of the two polarization-resolved signatures, the $\Kpt$ splitting follows the deformation of the Heisenberg triplets, while the $\Mpt$ weight follows the approach of stripe order.

These results suggest how to read polarized neutron data on easy-plane triangular antiferromagnets such as the ytterbium delafossites~\cite{Dai2021,scheie2023natphys,scheie2024prb}. A splitting between the $S^{zz}$ and $S^{xx}$ peaks at $\Kpt$ is expected whenever $\Delta<1$. With $q_K$ fixed by the exchange model, it gives a leading-order estimate of the anisotropy, but by itself it says nothing about whether the material is a spin liquid. Low-energy weight at $\Mpt$ instead indicates how close the material lies to stripe order. In a scattering experiment, these components enter through the neutron polarization factor, which selects spin components perpendicular to the momentum transfer and weights them by the anisotropic $g$ factors; they can be separated by neutron polarization analysis or through the dependence on the out-of-plane momentum.

\section{Discussion}
\label{sec:Discussion}

We have systematically investigated the evolution of the low-energy spectrum and eigenstates of the spin-1/2 $J_1$--$J_2$ triangular-lattice XXZ antiferromagnet from the Heisenberg to the XY limit. Our results provide a microscopic understanding of how the intermediate regime between the $120^\circ$ and stripe-ordered phases evolves under easy-plane exchange anisotropy and, in particular, how the characteristic signatures of the U(1) DSL respond to this deformation of the Hamiltonian.

The evolution of the low-energy spectrum can be understood to a remarkable extent using perturbation theory about the Heisenberg limit. Apart from an overall rescaling of the Hamiltonian, the easy-plane anisotropy $\Delta$ enters through a rank-two spin tensor. The Wigner--Eckart theorem then dictates that the members of a spin-triplet multiplet split linearly in the perturbative parameter $\lambda = 3 (1-\Delta)/(2+\Delta)$, with slopes determined by expectation values in the Heisenberg eigenstates, whereas the energies of spin-singlet states acquire corrections only at second order in $\lambda$. The exact spectra follow these predictions quantitatively over a surprisingly broad range of anisotropy, extending well beyond the immediate vicinity of the Heisenberg limit, with departures mainly where levels approach one another.

These distinct responses of the low-energy excitations provide a natural explanation for the evolution of the intermediate regime. On the $120^\circ$-ordered side, the onset of the intermediate regime is associated with a crossing between a singlet excitation and a member of the magnetic tower of states, whose position initially shifts linearly with $\lambda$. On the stripe-ordered side, the relevant spectral feature is an avoided crossing between two states that are spin singlets at the Heisenberg point, and its position consequently shifts at second order in $\lambda$. 

While the former shifts only modestly toward larger $J_2/J_1$, the latter moves steadily toward smaller $J_2/J_1$, from approximately 0.156 at the Heisenberg point to 0.102 at the XY point. Thus, the narrowing of the intermediate regime occurs predominantly from the stripe-ordered side. In the XY limit, the separation between these two spectral features becomes comparable to the finite-size rounding expected for a direct transition between the two magnetically ordered phases. These observations are broadly consistent with previous DMRG studies, which found that the intermediate phase disappears for sufficiently strong easy-plane anisotropy, giving way to a direct transition between the $120^\circ$ and stripe-ordered phases near $\Delta \simeq 0.3$~\cite{zhu2017,gallegos2025}.

It is found that the characteristic signatures of the U(1) DSL remain in the presence of moderate easy-plane anisotropy. The maximum overlap between the exact ground state and the Gutzwiller-projected Dirac sea remains above or approximately equal to 0.90 down to $\Delta=0.5$, compared with 0.92 at the Heisenberg point. A similar degree of overlap is found for the low-energy excited states with the variational wavefunctions representing monopoles and fermion bilinears of the U(1) DSL. Increasing easy-plane anisotropy affects this correspondence in two ways. Mainly, the range of $J_2/J_1$ over which the U(1) DSL wavefunctions provide a good description of the exact eigenstates becomes narrower, as stripe order advances into the intermediate regime. Within the remaining regime, the overlaps decrease only slowly, as expected from the absence of a linear term for singlets, and the decrease becomes appreciable only near the XY limit. This holds alike for the ground state and for the characteristic low-energy excitations of the U(1) DSL. These results indicate that the Heisenberg limit is the most favorable setting for the realization of the U(1) DSL within the family of Hamiltonians considered here.

Our results also have implications for the recent debate concerning the nature of the intermediate phase in the Heisenberg model. The large wavefunction overlaps and the correspondence between the symmetry quantum numbers of the exact low-energy eigenstates and those of the U(1) DSL provide favorable evidence for the relevance of the U(1) DSL description on the length scale accessible to our calculations. However, recent DMRG studies find a lower-energy state whose dynamical response resembles that of the $120^\circ$ state, competing with a state exhibiting U(1) DSL characteristics, and leave open whether it is weakly ordered~\cite{jiang2026}. In this interpretation, the slow depreciation of the DSL characteristics with no clear spectral signatures of an intervening phase transition in our results would imply that the competition between the DSL ground state and the competing weakly ordered state remains strong throughout the intermediate region before the stripe order takes over near the XY limit.

An alternative interpretation, however, is that the U(1) DSL itself evolves continuously in response to easy-plane anisotropy. Since the mean-field DSL ansatz, and hence every trial state employed in our analysis, is independent of the anisotropy (Appendix~\ref{app:dsl-overlaps}), the moderate reduction in the overlaps may partly reflect the non-trivial deformation of the DSL wavefunctions away from their isotropic counterparts. The present study cannot reliably distinguish between the two scenarios. We may need to consider a viable candidate wavefunction for the deformed version of the U(1) DSL in the presence of the exchange anisotropy. A natural first step would be to supplement the trial states with a $\Delta$-dependent spin Jastrow factor, which the reduced spin symmetry allows.

The dynamical spin structure factor provides a complementary characterization of the intermediate regime. At the Heisenberg point, our results on the 36-site torus agree closely with the DMRG results for the lower-energy state of Ref.~\cite{jiang2026} at the $\Kpt$ point and qualitatively at the $\Mpt$ point. This agreement suggests that the two calculations capture similar low-energy spin correlations, although it does not by itself distinguish between the U(1) DSL and a weakly ordered state. The reason is that the spin operator reaches only Heisenberg triplets, and the dominant level at $\Kpt$ is both the lowest triplet of the $120^\circ$ tower and the triplet monopole of the U(1) DSL. 

Under easy-plane anisotropy, the response at the $\Kpt$ point separates into the component along the anisotropy axis, $S^{zz}(\mathbf{q},\omega)$, whose peak shifts toward higher energies, and the easy-plane component, $S^{xx}(\mathbf{q},\omega)$, whose peak shifts toward lower energies. The splitting is given to leading order by $3q_K(1-\Delta)$, providing a direct connection between the symmetry-resolved spectrum and the polarization dependence of the dynamical spin response. Because it follows from the action of the anisotropy on a triplet, this splitting does not by itself diagnose a spin liquid. The low-energy weight at the $\Mpt$ point, which rises sharply once the stripe edge passes, instead tracks the approach of stripe order. These predictions may be relevant to polarization-resolved inelastic neutron scattering studies of triangular-lattice antiferromagnets with easy-plane anisotropy, such as the ytterbium-based delafossites.

Finally, we emphasize the limitations associated with the finite cluster employed in this work. The 36-site cluster is particularly well suited to the present study because it accommodates the ordering wavevectors of both competing magnetic phases, as well as the momenta associated with the characteristic low-energy excitations of the U(1) DSL, while preserving the full point-group symmetry of the triangular lattice. Nevertheless, the absence of finite-size scaling precludes a definitive determination of the nature of the intermediate phase in the thermodynamic limit. In particular, if a weakly magnetically ordered state and the U(1) DSL closely compete with each other, the low-energy spectra and symmetry quantum numbers on the length scale accessible to our calculations may be the reflection of such a close competition. Clear determination of the nature of the intermediate phase, therefore, would require computations that can be reliably extrapolated to the thermodynamic limit and construction of wavefunctions for the deformed version of the U(1) DSL in the presence of the XY anisotropy. 

\begin{acknowledgments}
Z.T., Z.Z., and Y.B.K. were supported by the Natural Sciences and Engineering Research Council of Canada (NSERC) Grant No. RGPIN-2023-03296 and the Centre for Quantum Materials at the University of Toronto. Computations at the University of Toronto were performed on the Fir cluster, which is hosted by the Digital Research Alliance of Canada. Z.T. is further supported by the Faculty of Arts and Science Top (FAST) Doctoral Fellowship; Z.Z. is further supported by the Ontario Graduate Scholarship. 
\end{acknowledgments}

\appendix
\section{Symmetry labels, low-lying spectrum and tower of states}
\label{app:spectra}

\subsection{Symmetry labels}

Each eigenstate is labeled by its momentum and by an irreducible representation of the little group of that momentum, following the conventions of Ref.~\cite{wietek2024}. The corresponding character tables are given in Table~\ref{tab:c6v}.

\begin{table}[!htbp]
\caption{Characters of the point groups $C_{6v}$, $C_{3v}$, $C_{2v}$ of the 36-site cluster. Momenta are written $\mathbf{k}=(k_x\mathbf{b}_1+k_y\mathbf{b}_2)/6$. The mirrors $\sigma_v$ lie along the nearest-neighbor bond directions and the mirrors $\sigma_d$ along the next-nearest-neighbor directions. The little group at $\Xpt$ ($\mathrm{A}$, $\mathrm{B}$) is $C_s$.}
\label{tab:c6v}
\begin{ruledtabular}
\begin{tabular}{lrrrrrr}
$C_{6v}$ ($\Gpt$) & $E$ & $2C_6$ & $2C_3$ & $C_2$ & $3\sigma_v$ & $3\sigma_d$ \\
\hline
$A_1$ & 1 & 1 & 1 & 1 & 1 & 1 \\
$A_2$ & 1 & 1 & 1 & 1 & $-1$ & $-1$ \\
$B_1$ & 1 & $-1$ & 1 & $-1$ & 1 & $-1$ \\
$B_2$ & 1 & $-1$ & 1 & $-1$ & $-1$ & 1 \\
$E_1$ & 2 & 1 & $-1$ & $-2$ & 0 & 0 \\
$E_2$ & 2 & $-1$ & $-1$ & 2 & 0 & 0 \\
\hline
$C_{3v}$ ($\Kpt$) & $E$ & $2C_3$ & $3\sigma_v$ & & & \\
\hline
$A_1$ & 1 & 1 & 1 & & & \\
$A_2$ & 1 & 1 & $-1$ & & & \\
$E$   & 2 & $-1$ & 0 & & & \\
\hline
$C_{2v}$ ($\Mpt$) & $E$ & $C_2$ & $\sigma_v$ & $\sigma_d$ & & \\
\hline
$A_1$ & 1 & 1 & 1 & 1 & & \\
$A_2$ & 1 & 1 & $-1$ & $-1$ & & \\
$B_1$ & 1 & $-1$ & $-1$ & 1 & & \\
$B_2$ & 1 & $-1$ & 1 & $-1$ & & \\
\end{tabular}
\end{ruledtabular}
\end{table}

\subsection{Evolution of the spectra}

The two spectral features used in Sec.~\ref{sec:spectrum} to delineate the intermediate regime were extracted from the complete low-energy spectra of the cluster. In this appendix we present these spectra and show that the low-energy states on the two sides of the intermediate regime carry the symmetry labels of the $120^\circ$ and stripe-ordered phases at every value of the anisotropy, and that the corresponding towers of states become more sharply defined as the XY limit is approached.

\begin{figure*}[!htbp]
\includegraphics[width=\textwidth]{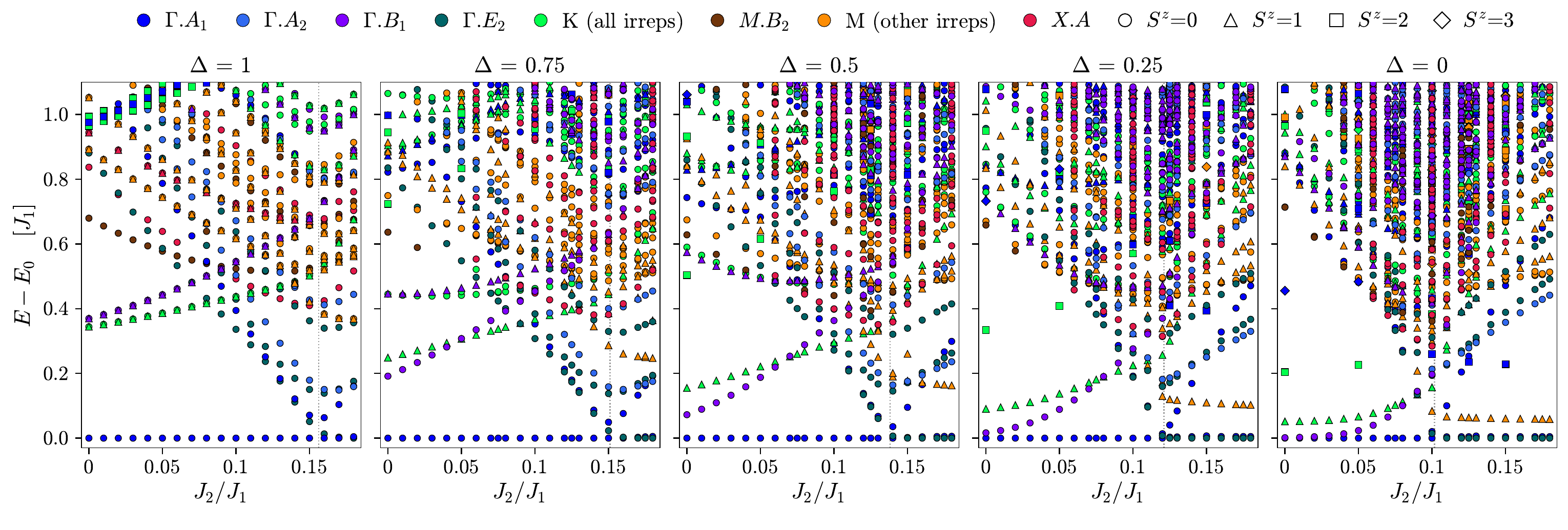}
\caption{Spectral flow of the 36-site torus: every computed level with $E-E_0\le1.1$ against $J_2$ at $\Delta=1$, $0.75$, $0.5$, $0.25$ and $0$. Color: sector ($\secl{\Gamma}{\Aone}$, $\secl{\Gamma}{\Atwo}$, $\secl{\Gamma}{\Bone}$, $\secl{\Gamma}{\Etwo}$, $\Kpt$, $\secl{M}{\Btwo}$, the other irreps at $\Mpt$, and $\secl{X}{\mathrm{A}}$). Marker: $S^z$ sector (circle 0, triangle 1, square 2, diamond 3), which at $\Delta=1$ is the total spin $S$ of the level. Dotted vertical line: the minimum of the $\secl{\Gamma}{\Aone}'$ gap, the stripe-side marker of Fig.~\ref{fig:phase}(a). Levels are shown where $J_2$ was sampled; the $S^z=2$, $3$ sectors exist only at $J_2=0.05$, $0.10$, $0.125$, $0.15$ for $\Delta<1$.}
\label{fig:specflow}
\end{figure*}

Figure~\ref{fig:specflow} shows all computed levels within $1.1J_1$ of the ground state as a function of $J_2/J_1$ for the five values of $\Delta$. The low-energy levels can be followed continuously from the Heisenberg to the XY limit, and their evolution is of the two kinds discussed in Sec.~\ref{sec:Response}: the spin-triplet levels split into their $S^z$ components, with the $S^z=0$ member of the $\secl{\Gamma}{\Bone}$ triplet moving down to become the chirality partner of the ground state, while the levels that are spin singlets at the Heisenberg point retain their order and their overall dependence on $J_2/J_1$. The most significant change occurs on the stripe-ordered side, where the stripe-related levels $\secl{\Gamma}{\Etwo}$ and $\secl{\Gamma}{\Aone}'$ descend more steeply with $J_2/J_1$ as $\Delta$ decreases, so that the ground-state level crossing moves toward smaller $J_2/J_1$. At the same time, the towers of the two ordered phases separate from the remaining levels of their sectors (Fig.~\ref{fig:towers}).

\subsection{Towers of states}

\begin{table}[!htbp]
\caption{Content of the towers of states on the 36-site torus: the number of levels of each momentum and irrep at each total spin or $S_z$. Heisenberg point: levels labeled by total spin $S$, $E-E_0=S(S+1)/(2\chi N)$. Easy plane: levels labeled by $m=S^z$, $E-E_0=m^2/(2\chi_{zz}N)$. $\Kpt$ counts one point of the star ($\Kpt'$ carries the same); $\Mpt$ counts the three points together.}
\label{tab:tower}
\begin{ruledtabular}
\begin{tabular}{lcccccc}
 & \multicolumn{3}{c}{$120\degree$, SU(2)} & \multicolumn{3}{c}{stripe, SU(2)} \\
$S$ & $\secl{\Gamma}{A_1}$ & $\secl{\Gamma}{B_1}$ & $\secl{K}{A_1}$ & $\secl{\Gamma}{A_1}$ & $\secl{\Gamma}{E_2}$ & $\secl{M}{A_1}$ \\
\hline
0 & 1 & 0 & 0 & 1 & 1 & 0 \\
1 & 0 & 1 & 1 & 0 & 0 & 3 \\
2 & 1 & 0 & 2 & 1 & 1 & 0 \\
3 & 1 & 2 & 2 & 0 & 0 & 3 \\
4 & 2 & 1 & 3 & 1 & 1 & 0 \\
\hline
 & \multicolumn{3}{c}{$120\degree$, U(1)$\times\mathbb{Z}_2$} & \multicolumn{3}{c}{stripe, U(1)} \\
$S^z$ & $\secl{\Gamma}{A_1}$ & $\secl{\Gamma}{B_1}$ & $\secl{K}{A_1}$ & $\secl{\Gamma}{A_1}$ & $\secl{\Gamma}{E_2}$ & $\secl{M}{A_1}$ \\
\hline
0 & 1 & 1 & 0 & 1 & 1 & 0 \\
1 & 0 & 0 & 1 & 0 & 0 & 3 \\
2 & 0 & 0 & 1 & 1 & 1 & 0 \\
3 & 1 & 1 & 0 & 0 & 0 & 3 \\
\end{tabular}
\end{ruledtabular}
\end{table}

\begin{figure}[!htbp]
\includegraphics[width=\linewidth]{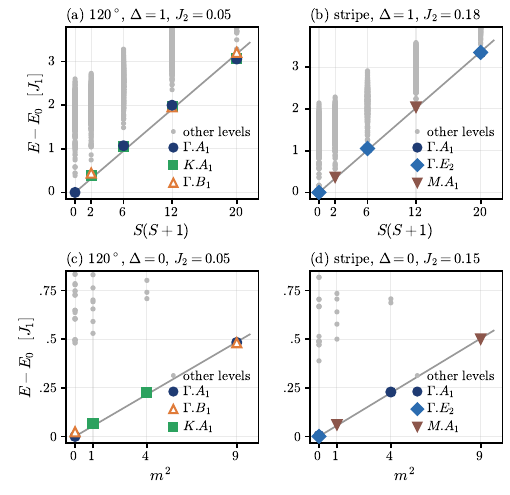}
\caption{Towers of states of the two ordered phases on the 36-site torus. Colored points: the lowest level of the indicated irrep in the $S^z=m$ sector, the tower members of Table~\ref{tab:tower}; gray points: all other computed levels of that sector below the frame. (a) Heisenberg point, $J_2=0.05$: the $120\degree$ tower against $S(S+1)$, the line is $S(S+1)/(2\chi N)$ with $\chi=0.087$. (b) Heisenberg point, $J_2=0.18$: the stripe tower, $\chi=0.082$. (c) XY point, $J_2=0.05$: the U(1)$\times\mathbb{Z}_2$ tower against $m^2$, the line is $m^2/(2\chi_{zz}N)$ with $\chi_{zz}=0.26$. (d) XY point, $J_2=0.15$: the U(1) tower, $\chi_{zz}=0.25$.}
\label{fig:towers}
\end{figure}

On a finite cluster, a state that breaks a continuous spin-rotation symmetry in the thermodynamic limit is represented by a tower of states: a set of low-lying levels whose energies scale as those of a quantum rotor and whose symmetry labels are fixed by the order parameter~\cite{bernu1992,bernu1994,lecheminant1995,wietek2017tos}. Table~\ref{tab:tower} lists the expected content for the two ordered phases, and Fig.~\ref{fig:towers} compares it with the computed spectra. At the Heisenberg point the levels are labeled by the total spin $S$ and follow $E-E_0\simeq S(S+1)/(2\chi N)$ up to $S=4$, with the $\secl{\Gamma}{\Aone}$, $\secl{\Gamma}{\Bone}$ and $\secl{K}{\Aone}$ content of the $120^\circ$ state at $J_2/J_1=0.05$ and the $\secl{\Gamma}{\Aone}$, $\secl{\Gamma}{\Etwo}$ and $\secl{M}{\Aone}$ content of the three stripe configurations at $J_2/J_1=0.18$. Below $\Delta=1$ the levels are labeled by $m=S^z$ and follow $E-E_0\simeq m^2/(2\chi_{zz}N)$. The stripe tower keeps its content, while in the planar $120^\circ$ state the two vector chiralities double every level~\cite{momoi1994}; the $\secl{\Gamma}{\Bone}$ level at $m=0$ is the chirality partner of the ground state followed in Figs.~\ref{fig:phase} and \ref{fig:response}. The towers are much more sharply defined at strong easy-plane anisotropy: at the Heisenberg point they lie at the bottom of a dense set of levels from $S=2$ onward, whereas in the XY limit they are isolated from all other levels by several times their own spacing.

\section{Structure factors}
\label{app:Sq}

\begin{figure}[!htbp]
    \centering
    \includegraphics[width=\linewidth]{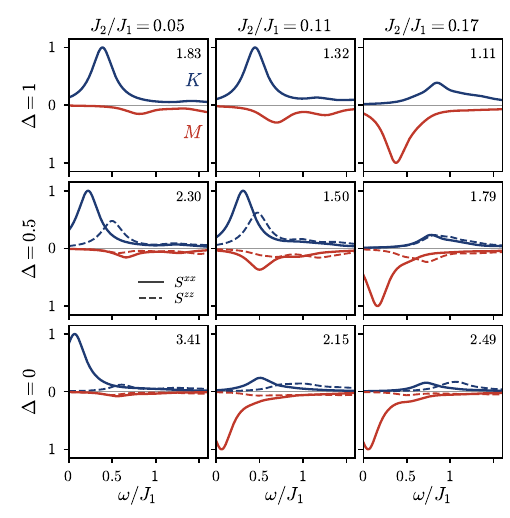}
    \caption{Dynamical spin structure factor of the lowest $\secl{\Gamma}{\Aone}$ state. The response at $\Kpt$ is drawn upward (blue) and that at $\Mpt$ downward (red); $S^{xx}$ solid, $S^{zz}$ dashed (the two coincide at $\Delta=1$). Each panel is normalized to its own maximum, given in its corner per site and per spin component. Lorentzian broadening $\eta=0.15J_1$.}
    \label{fig:dssf_grid}
\end{figure}

In Sec.~\ref{sec:DSSF} the dynamical spin structure factor was discussed along a single cut at $J_2/J_1=0.13$. Figure~\ref{fig:dssf_grid} shows that the two conclusions drawn there hold on both sides of the intermediate regime and inside it. At the Heisenberg point $S^{xx}(\mathbf{q},\omega)$ and $S^{zz}(\mathbf{q},\omega)$ coincide. Away from it, the response at the $\Kpt$ point separates into an $S^{xx}$ peak at lower energy and an $S^{zz}$ peak at higher energy for every $J_2/J_1$, as expected from the first-order splitting of the $\secl{K}{\Aone}$ triplet, while the response at the $\Mpt$ point grows upon approaching the stripe-ordered side and does so at smaller $J_2/J_1$ as $\Delta$ decreases. The behavior found at $J_2/J_1=0.13$ is therefore representative of the whole parameter range.

\begin{figure}[!htbp]
    \centering
    \includegraphics[width=\linewidth]{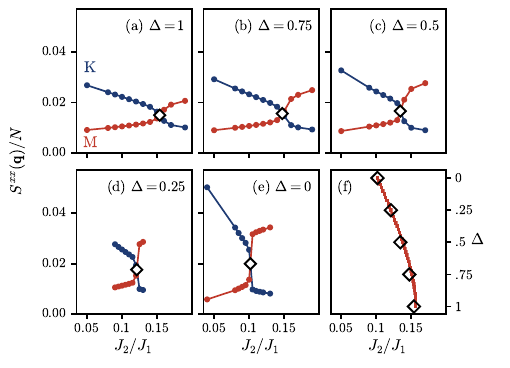}
    \caption{Equal-time structure factor of the lowest $\secl{\Gamma}{\Aone}$. (a)--(e) $S^{xx}(\mathbf{q})/N$ at $\Kpt$ (blue) and $\Mpt$ (red) against $J_2$. The diamond marker is where the two structure factors are equal. The two curves cross at $J_2/J_1=0.154$, $0.147$, $0.134$, $0.121$ and $0.102$ for $\Delta=1$, $0.75$, $0.5$, $0.25$ and $0$, within $0.004$ of the minimum of the $\secl{\Gamma}{\Aone}'$ gap. (f) The crossing on the $J_2, \Delta$ plane, compared with the stripe-side marker of Fig.~\ref{fig:phase}.}
    \label{fig:sssfwindow}
\end{figure}

The equal-time structure factor provides an independent check of the stripe-side spectral feature of Fig.~\ref{fig:phase}(a). Figure~\ref{fig:sssfwindow} shows $S^{xx}(\mathbf{q})/N$ of the lowest $\secl{\Gamma}{\Aone}$ state at the $\Kpt$ and $\Mpt$ points. The dominant correlations of the ground state change from those of the $120^\circ$ state to those of the stripe state where the two $\secl{\Gamma}{\Aone}$ levels exchange their character. The change becomes more abrupt as $\Delta$ decreases, reflecting the sharpening of the crossover into the stripe-ordered regime with increasing anisotropy.

\section{Dirac spin liquid trial states and overlaps}
\label{app:dsl-overlaps}

The trial states follow Ref.~\cite{wietek2024}. Here we show that the mean-field DSL ansatz, and hence every trial state, is independent of $J_2$ and $\Delta$, and we define the overlaps.

\subsection{Mean-field ansatz}

We write $\mathbf S_i=\tfrac12 f_i^\dagger\boldsymbol\sigma f_i$ with fermionic partons $f_i=(f_{i\uparrow},f_{i\downarrow})^T$, and the Gutzwiller projector $\mathcal P_G$ enforces one parton per site~\cite{abrikosov1965,wen2002}. Every bond of Eq.~\eqref{eq:H} carries $\sum_a w_aS_i^aS_j^a$ with $(w_x,w_y,w_z)=(1,1,\Delta)$. Decoupling it in the hopping channel, with singlet and triplet fields $\chi_{ij}=\langle f_i^\dagger f_j\rangle$ and $\xi^a_{ij}=\langle f_i^\dagger\sigma^a f_j\rangle$, gives the bond term $-\tfrac14\big(f_i^\dagger K_{ij}f_j+\mathrm{H.c.}\big)$ with
\begin{equation}
\begin{split}
K_{ij}={}&\tfrac12\big[(2+\Delta)\chi_{ij}^*\mathds{1}+(\Delta-2)\xi^{z*}_{ij}\sigma^z\big]\\
&-\tfrac{\Delta}{2}\big(\xi^{x*}_{ij}\sigma^x+\xi^{y*}_{ij}\sigma^y\big).
\end{split}
\label{eq:dsl-fock-kernel}
\end{equation}
The pairing and Hartree channels are obtained in the same way. The singlet weight $2+\Delta=\sum_aw_a$ is three times the overall factor $(2+\Delta)/3$ in Eq.~\eqref{eq:lambda}. Relative to the rescaled Heisenberg kernel, the rank-two part $-\lambda Q$ changes only the triplet coefficients, by $\tfrac43(\Delta-1)$ for $\xi^z$ and $-\tfrac23(\Delta-1)$ for each of $\xi^{x}$ and $\xi^{y}$, which sum to zero.

We impose the projective symmetry group (PSG) of the U(1) DSL~\cite{song2019} in the real-hopping gauge of Ref.~\cite{wietek2024}, in the class continuously connected to the SU(2)-symmetric case, in which spin rotations act without gauge transformations. Invariance under the global U(1) gauge rotation forbids pairing. Invariance under the spin rotations $R_z(\phi)$ and $R_x(\pi)$ forbids the magnetization and the triplet hoppings $\xi^a_{ij}$. 

The PSG also forbids second-neighbor hopping. The mirror $\sigma$ that exchanges $\mathbf a_1$ and $\mathbf a_2$, $(x,y)\to(y,x)$, fixes the second-neighbor bond between $\mathbf r=0$ and $\mathbf a_1+\mathbf a_2$. Combined with the gauge transformation $f_{\mathbf r}\to G_{\mathbf r}f_{\mathbf r}$, with $G_{x,y}=(-1)^{x+y+xy}$, it leaves the nearest-neighbor ansatz of Eq.~\eqref{eq:dsl-links} invariant, $u_{\sigma(i)\sigma(j)}=G_iG_ju_{ij}$, as one checks directly for each of the three bond directions. Since $G_0G_{\mathbf a_1+\mathbf a_2}=-1$, invariance requires $\chi_{0,\mathbf a_1+\mathbf a_2}=-\chi_{0,\mathbf a_1+\mathbf a_2}=0$. Every other second-neighbor bond is the image of this one under a lattice symmetry, which maps $\chi$ to $\chi$ up to a gauge sign, so all second-neighbor fields vanish and the decoupled $J_2$ term drops out. Translation symmetry makes the chemical potential uniform. Only the nearest-neighbor singlet hopping survives, and
\begin{equation}
\begin{aligned}
H_{\rm DSL}&=-t_1(\Delta)\sum_{\langle ij\rangle,\sigma}\big(u_{ij}f_{i\sigma}^\dagger f_{j\sigma}+\mathrm{H.c.}\big),\\
t_1(\Delta)&=J_1(2+\Delta)|\chi_1|/8.
\end{aligned}
\label{eq:dsl-mf}
\end{equation}
For $\mathbf r=x\mathbf a_1+y\mathbf a_2$, with $\mathbf a_1=(1,0)$ and $\mathbf a_2=(1/2,\sqrt3/2)$, the link signs~\cite{wietek2024}
\begin{equation}
\begin{aligned}
u_{\mathbf r,\mathbf r+\mathbf a_1}&=1,\qquad
u_{\mathbf r,\mathbf r+\mathbf a_2}=-(-1)^x,\\
u_{\mathbf r,\mathbf r+\mathbf a_1-\mathbf a_2}&=(-1)^x,
\end{aligned}
\label{eq:dsl-links}
\end{equation}
give flux $\pi$ through up triangles and zero through down triangles. Other PSG classes, in which $R_x(\pi)$ is combined with a gauge transformation, could allow $\xi^z_{ij}\neq0$. They describe distinct mean-field states and are not considered here.

Since $J_2$ drops out and $\Delta$ enters only through the positive scale $t_1(\Delta)$, the orbitals of Eq.~\eqref{eq:dsl-mf} are independent of $J_2$ and $\Delta$, and so is every trial state built from them. The triplet fields vanish identically in this ansatz, so it remains a self-consistent mean-field solution at every $\Delta$. At the mean-field level, a traceless exchange anisotropy therefore changes only the scale of the singlet hopping, consistent with Refs.~\cite{iqbal2026b,bose2025}. A deformation of the DSL by the anisotropy would require going beyond this ansatz, for example through a $\Delta$-dependent spin Jastrow factor or a different PSG class.

\subsection{Trial states}

We use the centered spinon boundary conditions of Ref.~\cite{wietek2024}, which shift the allowed momenta by $\mathbf k_s=(\pi/18)(-1,\sqrt3)$, corresponding to twists $-\pi/3$ and $+\pi/3$ around the two cycles of the torus. Each Dirac node then lies between three allowed momenta, and the half-filled state is a nondegenerate closed shell. The twist acts only on the partons and leaves the spin Hamiltonian periodic.

\emph{Dirac sea.} Filling the lower band of Eq.~\eqref{eq:dsl-mf} for both spins gives
\begin{equation}
|\Psi_0\rangle=\mathcal P_G\prod_{\mathbf k}d^\dagger_{\mathbf k,-,\uparrow}d^\dagger_{\mathbf k,-,\downarrow}|{\rm vac}\rangle\equiv\mathcal P_G|\Phi_0\rangle,
\label{eq:dsl-sea}
\end{equation}
a spin singlet at $\Gamma$, where $d^\dagger_{\mathbf k,\pm,\sigma}$ creates a parton in band $\pm$. With the Bloch-spinor phases of Ref.~\cite{wietek2024}, its normalized real part is the $\secl{\Gamma}{\Aone}$ vacuum trial state.

\emph{Fermion bilinears.} The states $\mathcal P_G\sum_{\sigma\sigma'}d^\dagger_{\mathbf p,+,\sigma}T_{\sigma\sigma'}d_{\mathbf h,-,\sigma'}|\Phi_0\rangle$ move one parton across the gap, with $\mathbf p$ and $\mathbf h$ among the six allowed momenta nearest the Dirac nodes. The choices $T=\mathds{1}$ and $T=\sigma^z$ give the spin singlet and the $m=0$ member of the spin triplet. Pairs with $\mathbf p=\mathbf h$ carry momentum $\Gamma$, and pairs at corresponding momenta of opposite nodes carry momentum $\Mpt$.

\emph{Monopoles.} We insert an additional uniform flux $\pm2\pi$, that is $\pm2\pi/(2N)$ per triangle, using the link phases of Fig.~9(a) of Ref.~\cite{wietek2024} and their reverse. Each Dirac cone then binds one zero mode per spin. Filling all negative-energy orbitals and placing two partons in the four zero-mode spin orbitals gives three spin singlets and one spin triplet for each sign of the flux~\cite{Song2019Natcomm,wietek2024}.

\subsection{Overlaps}

\begin{figure}[!htbp]
    \centering
    \includegraphics[width=\linewidth]{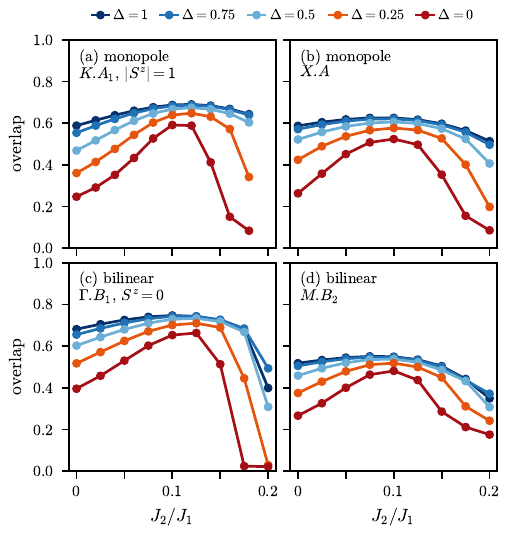}
    \caption{Overlaps of the exact levels with the monopole and particle--hole trial states of the DSL against $J_2$, in the normalization of Ref.~\cite{wietek2024}. (a) Spin-triplet monopole with the $|m|=1$ member of the $\secl{K}{\Aone}$ triplet, the lowest level at $\Kpt$ below $\Delta=1$. (b) Spin-singlet monopoles with the lowest $\secl{X}{\mathrm{A}}$ level. (c), (d) Particle--hole states (fermion bilinears) with the $m=0$ member of $\secl{\Gamma}{\Bone}$ and with the lowest $\secl{M}{\Btwo}$ level.}
    \label{fig:Dirac_ex}
\end{figure}

The amplitude of a projected determinant on a spin configuration $(\sigma_1,\dots,\sigma_N)$ is $\det[\varphi_a(i,\sigma_i)]_{i,a=1}^N$ in a fixed site order, where $\varphi_a$ are the occupied spin orbitals. We evaluate it for every configuration, so the overlaps are exact. We resolve the trial vectors into the symmetry sector of each ED level, specified by the momentum, the little-group irrep, and $m$. 

Each family is built from complete degenerate shells of the mean-field Hamiltonian. With the centered twist, the six momenta nearest the Dirac nodes form a single sixfold-degenerate level in each band, and the bilinears use all of them. The monopoles use all four zero-mode spin orbitals, for both signs of the flux. Every symmetry of the mean-field state maps such a shell onto itself, with reflections exchanging the two flux signs, and $\mathcal P_G$ commutes with these symmetries. Each family therefore spans a symmetry-invariant subspace, and the sector resolution gives the same overlaps as the full-Hilbert-space evaluation of Ref.~\cite{wietek2024}. After orthonormalizing the projected vectors of a family into a basis $\{|\phi_\alpha\rangle\}$ of their span $\mathcal B$, we use
\begin{equation}
\begin{aligned}
o_{n,\mathcal B}&=\Big(\sum_\alpha|\langle\phi_\alpha|n\rangle|^2\Big)^{1/2}=\|\Pi_{\mathcal B}|n\rangle\|,\\
\Pi_{\mathcal B}&=\sum_\alpha|\phi_\alpha\rangle\langle\phi_\alpha|,
\end{aligned}
\label{eq:dsl-overlap}
\end{equation}
which reduces to $|\langle\psi|n\rangle|$ for a single normalized trial state $|\psi\rangle$.

\subsection{Quadratic response of singlet overlaps}

For an isolated Heisenberg singlet $|n\rangle$ of energy $E_n^{(0)}$, let $R_n$ be the inverse of $H_1-E_n^{(0)}$ on the complement of $|n\rangle$ in its symmetry sector, with $R_n|n\rangle=0$. For the rescaled Hamiltonian $H_1-\lambda Q$ in Eq.~\eqref{eq:lambda}, set $|u_n\rangle=R_nQ|n\rangle$ and $|v_n\rangle=R_nQ|u_n\rangle$. With $\langle n|n(\lambda)\rangle$ real and positive, the normalized state is
\begin{equation}
\begin{split}
|n(\lambda)\rangle={}&|n\rangle+\lambda |u_n\rangle\\
&+\lambda^2\left(|v_n\rangle-\tfrac12
 \langle u_n|u_n\rangle |n\rangle\right)+O(\lambda^3).
\end{split}
\end{equation}
The rank-two operator $Q$ gives $|u_n\rangle$ total spin two, so $\Pi_{\mathcal B}|u_n\rangle=0$ for any trial subspace without an $S=2$ component. This holds for every family above: the Dirac sea and the singlet monopoles are singlets, and a single particle--hole excitation has $S\le1$. Inserting the state into Eq.~\eqref{eq:dsl-overlap} gives the coefficient in Eq.~\eqref{eq:overlap-response},
\begin{equation}
\begin{split}
c_{n,\mathcal B}={}&2\operatorname{Re}
 \langle n|\Pi_{\mathcal B}|v_n\rangle\\
&-o_{n,\mathcal B}^2(0)\langle u_n|u_n\rangle .
\end{split}
\label{eq:dsl-overlap-curvature}
\end{equation}

\bibliography{refs}

\begin{thebibliography}{53}%
\makeatletter
\providecommand \@ifxundefined [1]{%
 \@ifx{#1\undefined}
}%
\providecommand \@ifnum [1]{%
 \ifnum #1\expandafter \@firstoftwo
 \else \expandafter \@secondoftwo
 \fi
}%
\providecommand \@ifx [1]{%
 \ifx #1\expandafter \@firstoftwo
 \else \expandafter \@secondoftwo
 \fi
}%
\providecommand \natexlab [1]{#1}%
\providecommand \enquote  [1]{``#1''}%
\providecommand \bibnamefont  [1]{#1}%
\providecommand \bibfnamefont [1]{#1}%
\providecommand \citenamefont [1]{#1}%
\providecommand \href@noop [0]{\@secondoftwo}%
\providecommand \href [0]{\begingroup \@sanitize@url \@href}%
\providecommand \@href[1]{\@@startlink{#1}\@@href}%
\providecommand \@@href[1]{\endgroup#1\@@endlink}%
\providecommand \@sanitize@url [0]{\catcode `\\12\catcode `\$12\catcode `\&12\catcode `\#12\catcode `\^12\catcode `\_12\catcode `\%12\relax}%
\providecommand \@@startlink[1]{}%
\providecommand \@@endlink[0]{}%
\providecommand \url  [0]{\begingroup\@sanitize@url \@url }%
\providecommand \@url [1]{\endgroup\@href {#1}{\urlprefix }}%
\providecommand \urlprefix  [0]{URL }%
\providecommand \Eprint [0]{\href }%
\providecommand \doibase [0]{https://doi.org/}%
\providecommand \selectlanguage [0]{\@gobble}%
\providecommand \bibinfo  [0]{\@secondoftwo}%
\providecommand \bibfield  [0]{\@secondoftwo}%
\providecommand \translation [1]{[#1]}%
\providecommand \BibitemOpen [0]{}%
\providecommand \bibitemStop [0]{}%
\providecommand \bibitemNoStop [0]{.\EOS\space}%
\providecommand \EOS [0]{\spacefactor3000\relax}%
\providecommand \BibitemShut  [1]{\csname bibitem#1\endcsname}%
\let\auto@bib@innerbib\@empty
\bibitem [{\citenamefont {Balents}(2010)}]{balents2010}%
  \BibitemOpen
  \bibfield  {author} {\bibinfo {author} {\bibfnamefont {L.}~\bibnamefont {Balents}},\ }\bibfield  {title} {\bibinfo {title} {Spin liquids in frustrated magnets},\ }\href {https://doi.org/10.1038/nature08917} {\bibfield  {journal} {\bibinfo  {journal} {Nature}\ }\textbf {\bibinfo {volume} {464}},\ \bibinfo {pages} {199} (\bibinfo {year} {2010})}\BibitemShut {NoStop}%
\bibitem [{\citenamefont {Anderson}(1973)}]{Anderson1973}%
  \BibitemOpen
  \bibfield  {author} {\bibinfo {author} {\bibfnamefont {P.~W.}\ \bibnamefont {Anderson}},\ }\bibfield  {title} {\bibinfo {title} {Resonating valence bonds: A new kind of insulator?},\ }\href {https://doi.org/10.1016/0025-5408(73)90167-0} {\bibfield  {journal} {\bibinfo  {journal} {Mater. Res. Bull.}\ }\textbf {\bibinfo {volume} {8}},\ \bibinfo {pages} {153} (\bibinfo {year} {1973})}\BibitemShut {NoStop}%
\bibitem [{\citenamefont {Fazekas}\ and\ \citenamefont {Anderson}(1974)}]{Fazekas1974}%
  \BibitemOpen
  \bibfield  {author} {\bibinfo {author} {\bibfnamefont {P.}~\bibnamefont {Fazekas}}\ and\ \bibinfo {author} {\bibfnamefont {P.~W.}\ \bibnamefont {Anderson}},\ }\bibfield  {title} {\bibinfo {title} {On the ground state properties of the anisotropic triangular antiferromagnet},\ }\href {https://doi.org/10.1080/14786439808206568} {\bibfield  {journal} {\bibinfo  {journal} {Philos. Mag.}\ }\textbf {\bibinfo {volume} {30}},\ \bibinfo {pages} {423} (\bibinfo {year} {1974})}\BibitemShut {NoStop}%
\bibitem [{\citenamefont {Moessner}\ and\ \citenamefont {Sondhi}(2001)}]{Moessner2001}%
  \BibitemOpen
  \bibfield  {author} {\bibinfo {author} {\bibfnamefont {R.}~\bibnamefont {Moessner}}\ and\ \bibinfo {author} {\bibfnamefont {S.~L.}\ \bibnamefont {Sondhi}},\ }\bibfield  {title} {\bibinfo {title} {Resonating valence bond phase in the triangular lattice quantum dimer model},\ }\href {https://doi.org/10.1103/PhysRevLett.86.1881} {\bibfield  {journal} {\bibinfo  {journal} {Phys. Rev. Lett.}\ }\textbf {\bibinfo {volume} {86}},\ \bibinfo {pages} {1881} (\bibinfo {year} {2001})}\BibitemShut {NoStop}%
\bibitem [{\citenamefont {Huse}\ and\ \citenamefont {Elser}(1988)}]{Huse1988}%
  \BibitemOpen
  \bibfield  {author} {\bibinfo {author} {\bibfnamefont {D.~A.}\ \bibnamefont {Huse}}\ and\ \bibinfo {author} {\bibfnamefont {V.}~\bibnamefont {Elser}},\ }\bibfield  {title} {\bibinfo {title} {Simple variational wave functions for two-dimensional {H}eisenberg spin-1/2 antiferromagnets},\ }\href {https://doi.org/10.1103/PhysRevLett.60.2531} {\bibfield  {journal} {\bibinfo  {journal} {Phys. Rev. Lett.}\ }\textbf {\bibinfo {volume} {60}},\ \bibinfo {pages} {2531} (\bibinfo {year} {1988})}\BibitemShut {NoStop}%
\bibitem [{\citenamefont {Miyake}(1992)}]{Miyake1992}%
  \BibitemOpen
  \bibfield  {author} {\bibinfo {author} {\bibfnamefont {S.~J.}\ \bibnamefont {Miyake}},\ }\bibfield  {title} {\bibinfo {title} {Spin-wave results for the staggered magnetization of triangular {H}eisenberg antiferromagnet},\ }\href {https://doi.org/10.1143/JPSJ.61.983} {\bibfield  {journal} {\bibinfo  {journal} {J. Phys. Soc. Jpn.}\ }\textbf {\bibinfo {volume} {61}},\ \bibinfo {pages} {983} (\bibinfo {year} {1992})}\BibitemShut {NoStop}%
\bibitem [{\citenamefont {Bernu}\ \emph {et~al.}(1992)\citenamefont {Bernu}, \citenamefont {Lhuillier},\ and\ \citenamefont {Pierre}}]{bernu1992}%
  \BibitemOpen
  \bibfield  {author} {\bibinfo {author} {\bibfnamefont {B.}~\bibnamefont {Bernu}}, \bibinfo {author} {\bibfnamefont {C.}~\bibnamefont {Lhuillier}},\ and\ \bibinfo {author} {\bibfnamefont {L.}~\bibnamefont {Pierre}},\ }\bibfield  {title} {\bibinfo {title} {Signature of {N}\'eel order in exact spectra of quantum antiferromagnets on finite lattices},\ }\href {https://doi.org/10.1103/PhysRevLett.69.2590} {\bibfield  {journal} {\bibinfo  {journal} {Phys. Rev. Lett.}\ }\textbf {\bibinfo {volume} {69}},\ \bibinfo {pages} {2590} (\bibinfo {year} {1992})}\BibitemShut {NoStop}%
\bibitem [{\citenamefont {Chubukov}\ \emph {et~al.}(1994)\citenamefont {Chubukov}, \citenamefont {Sachdev},\ and\ \citenamefont {Senthil}}]{AVChubukov_1994}%
  \BibitemOpen
  \bibfield  {author} {\bibinfo {author} {\bibfnamefont {A.~V.}\ \bibnamefont {Chubukov}}, \bibinfo {author} {\bibfnamefont {S.}~\bibnamefont {Sachdev}},\ and\ \bibinfo {author} {\bibfnamefont {T.}~\bibnamefont {Senthil}},\ }\bibfield  {title} {\bibinfo {title} {Large-{$S$} expansion for quantum antiferromagnets on a triangular lattice},\ }\href {https://doi.org/10.1088/0953-8984/6/42/019} {\bibfield  {journal} {\bibinfo  {journal} {J. Phys.: Condens. Matter}\ }\textbf {\bibinfo {volume} {6}},\ \bibinfo {pages} {8891} (\bibinfo {year} {1994})}\BibitemShut {NoStop}%
\bibitem [{\citenamefont {Bernu}\ \emph {et~al.}(1994)\citenamefont {Bernu}, \citenamefont {Lecheminant}, \citenamefont {Lhuillier},\ and\ \citenamefont {Pierre}}]{bernu1994}%
  \BibitemOpen
  \bibfield  {author} {\bibinfo {author} {\bibfnamefont {B.}~\bibnamefont {Bernu}}, \bibinfo {author} {\bibfnamefont {P.}~\bibnamefont {Lecheminant}}, \bibinfo {author} {\bibfnamefont {C.}~\bibnamefont {Lhuillier}},\ and\ \bibinfo {author} {\bibfnamefont {L.}~\bibnamefont {Pierre}},\ }\bibfield  {title} {\bibinfo {title} {Exact spectra, spin susceptibilities, and order parameter of the quantum {H}eisenberg antiferromagnet on the triangular lattice},\ }\href {https://doi.org/10.1103/PhysRevB.50.10048} {\bibfield  {journal} {\bibinfo  {journal} {Phys. Rev. B}\ }\textbf {\bibinfo {volume} {50}},\ \bibinfo {pages} {10048} (\bibinfo {year} {1994})}\BibitemShut {NoStop}%
\bibitem [{\citenamefont {Capriotti}\ \emph {et~al.}(1999)\citenamefont {Capriotti}, \citenamefont {Trumper},\ and\ \citenamefont {Sorella}}]{capriotti1999}%
  \BibitemOpen
  \bibfield  {author} {\bibinfo {author} {\bibfnamefont {L.}~\bibnamefont {Capriotti}}, \bibinfo {author} {\bibfnamefont {A.~E.}\ \bibnamefont {Trumper}},\ and\ \bibinfo {author} {\bibfnamefont {S.}~\bibnamefont {Sorella}},\ }\bibfield  {title} {\bibinfo {title} {Long-range {N}\'eel order in the triangular {H}eisenberg model},\ }\href {https://doi.org/10.1103/PhysRevLett.82.3899} {\bibfield  {journal} {\bibinfo  {journal} {Phys. Rev. Lett.}\ }\textbf {\bibinfo {volume} {82}},\ \bibinfo {pages} {3899} (\bibinfo {year} {1999})}\BibitemShut {NoStop}%
\bibitem [{\citenamefont {White}\ and\ \citenamefont {Chernyshev}(2007)}]{White2007}%
  \BibitemOpen
  \bibfield  {author} {\bibinfo {author} {\bibfnamefont {S.~R.}\ \bibnamefont {White}}\ and\ \bibinfo {author} {\bibfnamefont {A.~L.}\ \bibnamefont {Chernyshev}},\ }\bibfield  {title} {\bibinfo {title} {{N}e\'el order in square and triangular lattice {H}eisenberg models},\ }\href {https://doi.org/10.1103/PhysRevLett.99.127004} {\bibfield  {journal} {\bibinfo  {journal} {Phys. Rev. Lett.}\ }\textbf {\bibinfo {volume} {99}},\ \bibinfo {pages} {127004} (\bibinfo {year} {2007})}\BibitemShut {NoStop}%
\bibitem [{\citenamefont {Jolicoeur}\ \emph {et~al.}(1990)\citenamefont {Jolicoeur}, \citenamefont {Dagotto}, \citenamefont {Gagliano},\ and\ \citenamefont {Bacci}}]{Jolicoeur1990}%
  \BibitemOpen
  \bibfield  {author} {\bibinfo {author} {\bibfnamefont {T.}~\bibnamefont {Jolicoeur}}, \bibinfo {author} {\bibfnamefont {E.}~\bibnamefont {Dagotto}}, \bibinfo {author} {\bibfnamefont {E.}~\bibnamefont {Gagliano}},\ and\ \bibinfo {author} {\bibfnamefont {S.}~\bibnamefont {Bacci}},\ }\bibfield  {title} {\bibinfo {title} {Ground-state properties of the {$S=1/2$} {H}eisenberg antiferromagnet on a triangular lattice},\ }\href {https://doi.org/10.1103/PhysRevB.42.4800} {\bibfield  {journal} {\bibinfo  {journal} {Phys. Rev. B}\ }\textbf {\bibinfo {volume} {42}},\ \bibinfo {pages} {4800(R)} (\bibinfo {year} {1990})}\BibitemShut {NoStop}%
\bibitem [{\citenamefont {Lecheminant}\ \emph {et~al.}(1995)\citenamefont {Lecheminant}, \citenamefont {Bernu}, \citenamefont {Lhuillier},\ and\ \citenamefont {Pierre}}]{lecheminant1995}%
  \BibitemOpen
  \bibfield  {author} {\bibinfo {author} {\bibfnamefont {P.}~\bibnamefont {Lecheminant}}, \bibinfo {author} {\bibfnamefont {B.}~\bibnamefont {Bernu}}, \bibinfo {author} {\bibfnamefont {C.}~\bibnamefont {Lhuillier}},\ and\ \bibinfo {author} {\bibfnamefont {L.}~\bibnamefont {Pierre}},\ }\bibfield  {title} {\bibinfo {title} {{$J_1$-$J_2$} quantum {H}eisenberg antiferromagnet on the triangular lattice: A group-symmetry analysis of order by disorder},\ }\href {https://doi.org/10.1103/PhysRevB.52.6647} {\bibfield  {journal} {\bibinfo  {journal} {Phys. Rev. B}\ }\textbf {\bibinfo {volume} {52}},\ \bibinfo {pages} {6647} (\bibinfo {year} {1995})}\BibitemShut {NoStop}%
\bibitem [{\citenamefont {Manuel}\ and\ \citenamefont {Ceccatto}(1999)}]{Manuel1999}%
  \BibitemOpen
  \bibfield  {author} {\bibinfo {author} {\bibfnamefont {L.~O.}\ \bibnamefont {Manuel}}\ and\ \bibinfo {author} {\bibfnamefont {H.~A.}\ \bibnamefont {Ceccatto}},\ }\bibfield  {title} {\bibinfo {title} {Magnetic and quantum disordered phases in triangular-lattice {H}eisenberg antiferromagnets},\ }\href {https://doi.org/10.1103/PhysRevB.60.9489} {\bibfield  {journal} {\bibinfo  {journal} {Phys. Rev. B}\ }\textbf {\bibinfo {volume} {60}},\ \bibinfo {pages} {9489} (\bibinfo {year} {1999})}\BibitemShut {NoStop}%
\bibitem [{\citenamefont {Kaneko}\ \emph {et~al.}(2014)\citenamefont {Kaneko}, \citenamefont {Morita},\ and\ \citenamefont {Imada}}]{Kaneko2014}%
  \BibitemOpen
  \bibfield  {author} {\bibinfo {author} {\bibfnamefont {R.}~\bibnamefont {Kaneko}}, \bibinfo {author} {\bibfnamefont {S.}~\bibnamefont {Morita}},\ and\ \bibinfo {author} {\bibfnamefont {M.}~\bibnamefont {Imada}},\ }\bibfield  {title} {\bibinfo {title} {Gapless spin-liquid phase in an extended spin 1/2 triangular {H}eisenberg model},\ }\href {https://doi.org/10.7566/jpsj.83.093707} {\bibfield  {journal} {\bibinfo  {journal} {J. Phys. Soc. Jpn.}\ }\textbf {\bibinfo {volume} {83}},\ \bibinfo {pages} {093707} (\bibinfo {year} {2014})}\BibitemShut {NoStop}%
\bibitem [{\citenamefont {Li}\ \emph {et~al.}(2015)\citenamefont {Li}, \citenamefont {Bishop},\ and\ \citenamefont {Campbell}}]{Li2015}%
  \BibitemOpen
  \bibfield  {author} {\bibinfo {author} {\bibfnamefont {P.~H.~Y.}\ \bibnamefont {Li}}, \bibinfo {author} {\bibfnamefont {R.~F.}\ \bibnamefont {Bishop}},\ and\ \bibinfo {author} {\bibfnamefont {C.~E.}\ \bibnamefont {Campbell}},\ }\bibfield  {title} {\bibinfo {title} {Quasiclassical magnetic order and its loss in a spin-{$\frac{1}{2}$} {H}eisenberg antiferromagnet on a triangular lattice with competing bonds},\ }\href {https://doi.org/10.1103/PhysRevB.91.014426} {\bibfield  {journal} {\bibinfo  {journal} {Phys. Rev. B}\ }\textbf {\bibinfo {volume} {91}},\ \bibinfo {pages} {014426} (\bibinfo {year} {2015})}\BibitemShut {NoStop}%
\bibitem [{\citenamefont {Zhu}\ and\ \citenamefont {White}(2015)}]{Zhu2015}%
  \BibitemOpen
  \bibfield  {author} {\bibinfo {author} {\bibfnamefont {Z.}~\bibnamefont {Zhu}}\ and\ \bibinfo {author} {\bibfnamefont {S.~R.}\ \bibnamefont {White}},\ }\bibfield  {title} {\bibinfo {title} {Spin liquid phase of the {$S=\frac{1}{2}$} {$J_1$-$J_2$} {H}eisenberg model on the triangular lattice},\ }\href {https://doi.org/10.1103/PhysRevB.92.041105} {\bibfield  {journal} {\bibinfo  {journal} {Phys. Rev. B}\ }\textbf {\bibinfo {volume} {92}},\ \bibinfo {pages} {041105(R)} (\bibinfo {year} {2015})}\BibitemShut {NoStop}%
\bibitem [{\citenamefont {Bauer}\ and\ \citenamefont {Fj{\ae}restad}(2017)}]{bauer2017}%
  \BibitemOpen
  \bibfield  {author} {\bibinfo {author} {\bibfnamefont {D.-V.}\ \bibnamefont {Bauer}}\ and\ \bibinfo {author} {\bibfnamefont {J.~O.}\ \bibnamefont {Fj{\ae}restad}},\ }\bibfield  {title} {\bibinfo {title} {{S}chwinger-boson mean-field study of the {$J_1$-$J_2$} {H}eisenberg quantum antiferromagnet on the triangular lattice},\ }\href {https://doi.org/10.1103/PhysRevB.96.165141} {\bibfield  {journal} {\bibinfo  {journal} {Phys. Rev. B}\ }\textbf {\bibinfo {volume} {96}},\ \bibinfo {pages} {165141} (\bibinfo {year} {2017})}\BibitemShut {NoStop}%
\bibitem [{\citenamefont {Hu}\ \emph {et~al.}(2015)\citenamefont {Hu}, \citenamefont {Gong}, \citenamefont {Zhu},\ and\ \citenamefont {Sheng}}]{Hu2015}%
  \BibitemOpen
  \bibfield  {author} {\bibinfo {author} {\bibfnamefont {W.-J.}\ \bibnamefont {Hu}}, \bibinfo {author} {\bibfnamefont {S.-S.}\ \bibnamefont {Gong}}, \bibinfo {author} {\bibfnamefont {W.}~\bibnamefont {Zhu}},\ and\ \bibinfo {author} {\bibfnamefont {D.~N.}\ \bibnamefont {Sheng}},\ }\bibfield  {title} {\bibinfo {title} {Competing spin-liquid states in the spin-{$\frac{1}{2}$} {H}eisenberg model on the triangular lattice},\ }\href {https://doi.org/10.1103/PhysRevB.92.140403} {\bibfield  {journal} {\bibinfo  {journal} {Phys. Rev. B}\ }\textbf {\bibinfo {volume} {92}},\ \bibinfo {pages} {140403(R)} (\bibinfo {year} {2015})}\BibitemShut {NoStop}%
\bibitem [{\citenamefont {Saadatmand}\ and\ \citenamefont {McCulloch}(2016)}]{Saadatmand2016}%
  \BibitemOpen
  \bibfield  {author} {\bibinfo {author} {\bibfnamefont {S.~N.}\ \bibnamefont {Saadatmand}}\ and\ \bibinfo {author} {\bibfnamefont {I.~P.}\ \bibnamefont {McCulloch}},\ }\bibfield  {title} {\bibinfo {title} {Symmetry fractionalization in the topological phase of the spin-{$\frac{1}{2}$} {$J_1$-$J_2$} triangular {H}eisenberg model},\ }\href {https://doi.org/10.1103/PhysRevB.94.121111} {\bibfield  {journal} {\bibinfo  {journal} {Phys. Rev. B}\ }\textbf {\bibinfo {volume} {94}},\ \bibinfo {pages} {121111(R)} (\bibinfo {year} {2016})}\BibitemShut {NoStop}%
\bibitem [{\citenamefont {Saadatmand}\ and\ \citenamefont {McCulloch}(2017)}]{saadatmand2017}%
  \BibitemOpen
  \bibfield  {author} {\bibinfo {author} {\bibfnamefont {S.~N.}\ \bibnamefont {Saadatmand}}\ and\ \bibinfo {author} {\bibfnamefont {I.~P.}\ \bibnamefont {McCulloch}},\ }\bibfield  {title} {\bibinfo {title} {Detection and characterization of symmetry-broken long-range orders in the spin-{$\frac{1}{2}$} triangular {H}eisenberg model},\ }\href {https://doi.org/10.1103/PhysRevB.96.075117} {\bibfield  {journal} {\bibinfo  {journal} {Phys. Rev. B}\ }\textbf {\bibinfo {volume} {96}},\ \bibinfo {pages} {075117} (\bibinfo {year} {2017})}\BibitemShut {NoStop}%
\bibitem [{\citenamefont {Iqbal}\ \emph {et~al.}(2016)\citenamefont {Iqbal}, \citenamefont {Hu}, \citenamefont {Thomale}, \citenamefont {Poilblanc},\ and\ \citenamefont {Becca}}]{iqbal2016}%
  \BibitemOpen
  \bibfield  {author} {\bibinfo {author} {\bibfnamefont {Y.}~\bibnamefont {Iqbal}}, \bibinfo {author} {\bibfnamefont {W.-J.}\ \bibnamefont {Hu}}, \bibinfo {author} {\bibfnamefont {R.}~\bibnamefont {Thomale}}, \bibinfo {author} {\bibfnamefont {D.}~\bibnamefont {Poilblanc}},\ and\ \bibinfo {author} {\bibfnamefont {F.}~\bibnamefont {Becca}},\ }\bibfield  {title} {\bibinfo {title} {Spin liquid nature in the {H}eisenberg {$J_1$-$J_2$} triangular antiferromagnet},\ }\href {https://doi.org/10.1103/PhysRevB.93.144411} {\bibfield  {journal} {\bibinfo  {journal} {Phys. Rev. B}\ }\textbf {\bibinfo {volume} {93}},\ \bibinfo {pages} {144411} (\bibinfo {year} {2016})}\BibitemShut {NoStop}%
\bibitem [{\citenamefont {Hu}\ \emph {et~al.}(2016)\citenamefont {Hu}, \citenamefont {Gong},\ and\ \citenamefont {Sheng}}]{Hu2016}%
  \BibitemOpen
  \bibfield  {author} {\bibinfo {author} {\bibfnamefont {W.-J.}\ \bibnamefont {Hu}}, \bibinfo {author} {\bibfnamefont {S.-S.}\ \bibnamefont {Gong}},\ and\ \bibinfo {author} {\bibfnamefont {D.~N.}\ \bibnamefont {Sheng}},\ }\bibfield  {title} {\bibinfo {title} {Variational {M}onte {C}arlo study of chiral spin liquid in quantum antiferromagnet on the triangular lattice},\ }\href {https://doi.org/10.1103/PhysRevB.94.075131} {\bibfield  {journal} {\bibinfo  {journal} {Phys. Rev. B}\ }\textbf {\bibinfo {volume} {94}},\ \bibinfo {pages} {075131} (\bibinfo {year} {2016})}\BibitemShut {NoStop}%
\bibitem [{\citenamefont {Wietek}\ and\ \citenamefont {L{\"a}uchli}(2017)}]{Wietek2017Chiral}%
  \BibitemOpen
  \bibfield  {author} {\bibinfo {author} {\bibfnamefont {A.}~\bibnamefont {Wietek}}\ and\ \bibinfo {author} {\bibfnamefont {A.~M.}\ \bibnamefont {L{\"a}uchli}},\ }\bibfield  {title} {\bibinfo {title} {Chiral spin liquid and quantum criticality in extended {$S=\frac{1}{2}$} {H}eisenberg models on the triangular lattice},\ }\href {https://doi.org/10.1103/PhysRevB.95.035141} {\bibfield  {journal} {\bibinfo  {journal} {Phys. Rev. B}\ }\textbf {\bibinfo {volume} {95}},\ \bibinfo {pages} {035141} (\bibinfo {year} {2017})}\BibitemShut {NoStop}%
\bibitem [{\citenamefont {Gong}\ \emph {et~al.}(2017)\citenamefont {Gong}, \citenamefont {Zhu}, \citenamefont {Zhu}, \citenamefont {Sheng},\ and\ \citenamefont {Yang}}]{Gong2017}%
  \BibitemOpen
  \bibfield  {author} {\bibinfo {author} {\bibfnamefont {S.-S.}\ \bibnamefont {Gong}}, \bibinfo {author} {\bibfnamefont {W.}~\bibnamefont {Zhu}}, \bibinfo {author} {\bibfnamefont {J.-X.}\ \bibnamefont {Zhu}}, \bibinfo {author} {\bibfnamefont {D.~N.}\ \bibnamefont {Sheng}},\ and\ \bibinfo {author} {\bibfnamefont {K.}~\bibnamefont {Yang}},\ }\bibfield  {title} {\bibinfo {title} {Global phase diagram and quantum spin liquids in a spin-{$\frac{1}{2}$} triangular antiferromagnet},\ }\href {https://doi.org/10.1103/PhysRevB.96.075116} {\bibfield  {journal} {\bibinfo  {journal} {Phys. Rev. B}\ }\textbf {\bibinfo {volume} {96}},\ \bibinfo {pages} {075116} (\bibinfo {year} {2017})}\BibitemShut {NoStop}%
\bibitem [{\citenamefont {Hu}\ \emph {et~al.}(2019)\citenamefont {Hu}, \citenamefont {Zhu}, \citenamefont {Eggert},\ and\ \citenamefont {He}}]{hu2019}%
  \BibitemOpen
  \bibfield  {author} {\bibinfo {author} {\bibfnamefont {S.}~\bibnamefont {Hu}}, \bibinfo {author} {\bibfnamefont {W.}~\bibnamefont {Zhu}}, \bibinfo {author} {\bibfnamefont {S.}~\bibnamefont {Eggert}},\ and\ \bibinfo {author} {\bibfnamefont {Y.-C.}\ \bibnamefont {He}},\ }\bibfield  {title} {\bibinfo {title} {{D}irac spin liquid on the spin-{$1/2$} triangular {H}eisenberg antiferromagnet},\ }\href {https://doi.org/10.1103/PhysRevLett.123.207203} {\bibfield  {journal} {\bibinfo  {journal} {Phys. Rev. Lett.}\ }\textbf {\bibinfo {volume} {123}},\ \bibinfo {pages} {207203} (\bibinfo {year} {2019})}\BibitemShut {NoStop}%
\bibitem [{\citenamefont {Jiang}\ and\ \citenamefont {Jiang}(2023)}]{Jiang_2023}%
  \BibitemOpen
  \bibfield  {author} {\bibinfo {author} {\bibfnamefont {Y.-F.}\ \bibnamefont {Jiang}}\ and\ \bibinfo {author} {\bibfnamefont {H.-C.}\ \bibnamefont {Jiang}},\ }\bibfield  {title} {\bibinfo {title} {Nature of quantum spin liquids of the {$S=\frac{1}{2}$} {H}eisenberg antiferromagnet on the triangular lattice: A parallel {DMRG} study},\ }\href {https://doi.org/10.1103/PhysRevB.107.L140411} {\bibfield  {journal} {\bibinfo  {journal} {Phys. Rev. B}\ }\textbf {\bibinfo {volume} {107}},\ \bibinfo {pages} {L140411} (\bibinfo {year} {2023})}\BibitemShut {NoStop}%
\bibitem [{\citenamefont {Wietek}\ \emph {et~al.}(2024)\citenamefont {Wietek}, \citenamefont {Capponi},\ and\ \citenamefont {L{\"a}uchli}}]{wietek2024}%
  \BibitemOpen
  \bibfield  {author} {\bibinfo {author} {\bibfnamefont {A.}~\bibnamefont {Wietek}}, \bibinfo {author} {\bibfnamefont {S.}~\bibnamefont {Capponi}},\ and\ \bibinfo {author} {\bibfnamefont {A.~M.}\ \bibnamefont {L{\"a}uchli}},\ }\bibfield  {title} {\bibinfo {title} {Quantum electrodynamics in {$2+1$} dimensions as the organizing principle of a triangular lattice antiferromagnet},\ }\href {https://doi.org/10.1103/PhysRevX.14.021010} {\bibfield  {journal} {\bibinfo  {journal} {Phys. Rev. X}\ }\textbf {\bibinfo {volume} {14}},\ \bibinfo {pages} {021010} (\bibinfo {year} {2024})}\BibitemShut {NoStop}%
\bibitem [{\citenamefont {Ma}\ \emph {et~al.}(2026)\citenamefont {Ma}, \citenamefont {Tu}, \citenamefont {Poilblanc},\ and\ \citenamefont {Chen}}]{ma2026}%
  \BibitemOpen
  \bibfield  {author} {\bibinfo {author} {\bibfnamefont {L.}~\bibnamefont {Ma}}, \bibinfo {author} {\bibfnamefont {W.-L.}\ \bibnamefont {Tu}}, \bibinfo {author} {\bibfnamefont {D.}~\bibnamefont {Poilblanc}},\ and\ \bibinfo {author} {\bibfnamefont {J.-Y.}\ \bibnamefont {Chen}},\ }\href {https://arxiv.org/abs/2606.31021} {\bibinfo {title} {Investigation of the {$J_1$-$J_2$} {H}eisenberg model on the triangular lattice: A study with projected entangled-pair states}} (\bibinfo {year} {2026}),\ \Eprint {https://arxiv.org/abs/2606.31021} {arXiv:2606.31021 [cond-mat.str-el]} \BibitemShut {NoStop}%
\bibitem [{\citenamefont {Jiang}\ \emph {et~al.}(2026)\citenamefont {Jiang}, \citenamefont {White}, \citenamefont {Kivelson},\ and\ \citenamefont {Jiang}}]{jiang2026}%
  \BibitemOpen
  \bibfield  {author} {\bibinfo {author} {\bibfnamefont {S.}~\bibnamefont {Jiang}}, \bibinfo {author} {\bibfnamefont {S.~R.}\ \bibnamefont {White}}, \bibinfo {author} {\bibfnamefont {S.~A.}\ \bibnamefont {Kivelson}},\ and\ \bibinfo {author} {\bibfnamefont {H.-C.}\ \bibnamefont {Jiang}},\ }\bibfield  {title} {\bibinfo {title} {Competing states in the {$S=1/2$} triangular-lattice {$J_1$-$J_2$} {H}eisenberg model: A dynamical density-matrix renormalization group study},\ }\href {https://doi.org/10.1103/zmnz-tkq2} {\bibfield  {journal} {\bibinfo  {journal} {Phys. Rev. Lett.}\ }\textbf {\bibinfo {volume} {137}},\ \bibinfo {pages} {056703} (\bibinfo {year} {2026})}\BibitemShut {NoStop}%
\bibitem [{\citenamefont {Zhu}\ \emph {et~al.}(2017)\citenamefont {Zhu}, \citenamefont {Maksimov}, \citenamefont {White},\ and\ \citenamefont {Chernyshev}}]{zhu2017}%
  \BibitemOpen
  \bibfield  {author} {\bibinfo {author} {\bibfnamefont {Z.}~\bibnamefont {Zhu}}, \bibinfo {author} {\bibfnamefont {P.~A.}\ \bibnamefont {Maksimov}}, \bibinfo {author} {\bibfnamefont {S.~R.}\ \bibnamefont {White}},\ and\ \bibinfo {author} {\bibfnamefont {A.~L.}\ \bibnamefont {Chernyshev}},\ }\bibfield  {title} {\bibinfo {title} {Disorder-induced mimicry of a spin liquid in {${\mathrm{YbMgGaO}}_{4}$}},\ }\href {https://doi.org/10.1103/PhysRevLett.119.157201} {\bibfield  {journal} {\bibinfo  {journal} {Phys. Rev. Lett.}\ }\textbf {\bibinfo {volume} {119}},\ \bibinfo {pages} {157201} (\bibinfo {year} {2017})}\BibitemShut {NoStop}%
\bibitem [{\citenamefont {Gallegos}\ \emph {et~al.}(2025)\citenamefont {Gallegos}, \citenamefont {Jiang}, \citenamefont {White},\ and\ \citenamefont {Chernyshev}}]{gallegos2025}%
  \BibitemOpen
  \bibfield  {author} {\bibinfo {author} {\bibfnamefont {C.~A.}\ \bibnamefont {Gallegos}}, \bibinfo {author} {\bibfnamefont {S.}~\bibnamefont {Jiang}}, \bibinfo {author} {\bibfnamefont {S.~R.}\ \bibnamefont {White}},\ and\ \bibinfo {author} {\bibfnamefont {A.~L.}\ \bibnamefont {Chernyshev}},\ }\bibfield  {title} {\bibinfo {title} {Phase diagram of the easy-axis triangular-lattice {$J_1$-$J_2$} model},\ }\href {https://doi.org/10.1103/PhysRevLett.134.196702} {\bibfield  {journal} {\bibinfo  {journal} {Phys. Rev. Lett.}\ }\textbf {\bibinfo {volume} {134}},\ \bibinfo {pages} {196702} (\bibinfo {year} {2025})}\BibitemShut {NoStop}%
\bibitem [{\citenamefont {Song}\ \emph {et~al.}(2019)\citenamefont {Song}, \citenamefont {Wang}, \citenamefont {Vishwanath},\ and\ \citenamefont {He}}]{Song2019Natcomm}%
  \BibitemOpen
  \bibfield  {author} {\bibinfo {author} {\bibfnamefont {X.-Y.}\ \bibnamefont {Song}}, \bibinfo {author} {\bibfnamefont {C.}~\bibnamefont {Wang}}, \bibinfo {author} {\bibfnamefont {A.}~\bibnamefont {Vishwanath}},\ and\ \bibinfo {author} {\bibfnamefont {Y.-C.}\ \bibnamefont {He}},\ }\bibfield  {title} {\bibinfo {title} {Unifying description of competing orders in two-dimensional quantum magnets},\ }\href {https://doi.org/10.1038/s41467-019-11727-3} {\bibfield  {journal} {\bibinfo  {journal} {Nat. Commun.}\ }\textbf {\bibinfo {volume} {10}},\ \bibinfo {pages} {4254} (\bibinfo {year} {2019})}\BibitemShut {NoStop}%
\bibitem [{\citenamefont {Lanczos}(1950)}]{lanczos1950}%
  \BibitemOpen
  \bibfield  {author} {\bibinfo {author} {\bibfnamefont {C.}~\bibnamefont {Lanczos}},\ }\bibfield  {title} {\bibinfo {title} {An iteration method for the solution of the eigenvalue problem of linear differential and integral operators},\ }\href {https://doi.org/10.6028/jres.045.026} {\bibfield  {journal} {\bibinfo  {journal} {J. Res. Natl. Bur. Stand.}\ }\textbf {\bibinfo {volume} {45}},\ \bibinfo {pages} {255} (\bibinfo {year} {1950})}\BibitemShut {NoStop}%
\bibitem [{\citenamefont {Cullum}\ and\ \citenamefont {Willoughby}(1985)}]{cullum1985}%
  \BibitemOpen
  \bibfield  {author} {\bibinfo {author} {\bibfnamefont {J.~K.}\ \bibnamefont {Cullum}}\ and\ \bibinfo {author} {\bibfnamefont {R.~A.}\ \bibnamefont {Willoughby}},\ }\href@noop {} {\emph {\bibinfo {title} {Lanczos Algorithms for Large Symmetric Eigenvalue Computations}}}\ (\bibinfo  {publisher} {Birkh\"auser},\ \bibinfo {year} {1985})\BibitemShut {NoStop}%
\bibitem [{\citenamefont {Momoi}(1994)}]{momoi1994}%
  \BibitemOpen
  \bibfield  {author} {\bibinfo {author} {\bibfnamefont {T.}~\bibnamefont {Momoi}},\ }\bibfield  {title} {\bibinfo {title} {Low-lying excited states of quantum antiferromagnets on a triangular lattice},\ }\href {https://doi.org/10.1007/bf02186877} {\bibfield  {journal} {\bibinfo  {journal} {J. Stat. Phys.}\ }\textbf {\bibinfo {volume} {75}},\ \bibinfo {pages} {707} (\bibinfo {year} {1994})}\BibitemShut {NoStop}%
\bibitem [{\citenamefont {Varshalovich}\ \emph {et~al.}(1988)\citenamefont {Varshalovich}, \citenamefont {Moskalev},\ and\ \citenamefont {Khersonskii}}]{varshalovich1988}%
  \BibitemOpen
  \bibfield  {author} {\bibinfo {author} {\bibfnamefont {D.~A.}\ \bibnamefont {Varshalovich}}, \bibinfo {author} {\bibfnamefont {A.~N.}\ \bibnamefont {Moskalev}},\ and\ \bibinfo {author} {\bibfnamefont {V.~K.}\ \bibnamefont {Khersonskii}},\ }\href {https://doi.org/10.1142/0270} {\emph {\bibinfo {title} {Quantum Theory of Angular Momentum}}}\ (\bibinfo  {publisher} {World Scientific},\ \bibinfo {address} {Singapore},\ \bibinfo {year} {1988})\BibitemShut {NoStop}%
\bibitem [{\citenamefont {Hermele}\ \emph {et~al.}(2005)\citenamefont {Hermele}, \citenamefont {Senthil},\ and\ \citenamefont {Fisher}}]{Hermele2005}%
  \BibitemOpen
  \bibfield  {author} {\bibinfo {author} {\bibfnamefont {M.}~\bibnamefont {Hermele}}, \bibinfo {author} {\bibfnamefont {T.}~\bibnamefont {Senthil}},\ and\ \bibinfo {author} {\bibfnamefont {M.~P.~A.}\ \bibnamefont {Fisher}},\ }\bibfield  {title} {\bibinfo {title} {Algebraic spin liquid as the mother of many competing orders},\ }\href {https://doi.org/10.1103/PhysRevB.72.104404} {\bibfield  {journal} {\bibinfo  {journal} {Phys. Rev. B}\ }\textbf {\bibinfo {volume} {72}},\ \bibinfo {pages} {104404} (\bibinfo {year} {2005})}\BibitemShut {NoStop}%
\bibitem [{\citenamefont {Song}\ \emph {et~al.}(2020)\citenamefont {Song}, \citenamefont {He}, \citenamefont {Vishwanath},\ and\ \citenamefont {Wang}}]{song2019}%
  \BibitemOpen
  \bibfield  {author} {\bibinfo {author} {\bibfnamefont {X.-Y.}\ \bibnamefont {Song}}, \bibinfo {author} {\bibfnamefont {Y.-C.}\ \bibnamefont {He}}, \bibinfo {author} {\bibfnamefont {A.}~\bibnamefont {Vishwanath}},\ and\ \bibinfo {author} {\bibfnamefont {C.}~\bibnamefont {Wang}},\ }\bibfield  {title} {\bibinfo {title} {From spinon band topology to the symmetry quantum numbers of monopoles in {D}irac spin liquids},\ }\href {https://doi.org/10.1103/PhysRevX.10.011033} {\bibfield  {journal} {\bibinfo  {journal} {Phys. Rev. X}\ }\textbf {\bibinfo {volume} {10}},\ \bibinfo {pages} {011033} (\bibinfo {year} {2020})}\BibitemShut {NoStop}%
\bibitem [{\citenamefont {Gagliano}\ and\ \citenamefont {Balseiro}(1987)}]{Gagliano1987}%
  \BibitemOpen
  \bibfield  {author} {\bibinfo {author} {\bibfnamefont {E.~R.}\ \bibnamefont {Gagliano}}\ and\ \bibinfo {author} {\bibfnamefont {C.~A.}\ \bibnamefont {Balseiro}},\ }\bibfield  {title} {\bibinfo {title} {Dynamical properties of quantum many-body systems at zero temperature},\ }\href {https://doi.org/10.1103/PhysRevLett.59.2999} {\bibfield  {journal} {\bibinfo  {journal} {Phys. Rev. Lett.}\ }\textbf {\bibinfo {volume} {59}},\ \bibinfo {pages} {2999} (\bibinfo {year} {1987})}\BibitemShut {NoStop}%
\bibitem [{\citenamefont {Ferrari}\ and\ \citenamefont {Becca}(2019)}]{ferrari2019}%
  \BibitemOpen
  \bibfield  {author} {\bibinfo {author} {\bibfnamefont {F.}~\bibnamefont {Ferrari}}\ and\ \bibinfo {author} {\bibfnamefont {F.}~\bibnamefont {Becca}},\ }\bibfield  {title} {\bibinfo {title} {Dynamical structure factor of the {$J_1$-$J_2$} {H}eisenberg model on the triangular lattice: Magnons, spinons, and gauge fields},\ }\href {https://doi.org/10.1103/PhysRevX.9.031026} {\bibfield  {journal} {\bibinfo  {journal} {Phys. Rev. X}\ }\textbf {\bibinfo {volume} {9}},\ \bibinfo {pages} {031026} (\bibinfo {year} {2019})}\BibitemShut {NoStop}%
\bibitem [{\citenamefont {Tang}\ \emph {et~al.}(2022)\citenamefont {Tang}, \citenamefont {Moritz},\ and\ \citenamefont {Devereaux}}]{Tang2022}%
  \BibitemOpen
  \bibfield  {author} {\bibinfo {author} {\bibfnamefont {T.}~\bibnamefont {Tang}}, \bibinfo {author} {\bibfnamefont {B.}~\bibnamefont {Moritz}},\ and\ \bibinfo {author} {\bibfnamefont {T.~P.}\ \bibnamefont {Devereaux}},\ }\bibfield  {title} {\bibinfo {title} {Spectra of a gapped quantum spin liquid with a strong chiral excitation on the triangular lattice},\ }\href {https://doi.org/10.1103/PhysRevB.106.064428} {\bibfield  {journal} {\bibinfo  {journal} {Phys. Rev. B}\ }\textbf {\bibinfo {volume} {106}},\ \bibinfo {pages} {064428} (\bibinfo {year} {2022})}\BibitemShut {NoStop}%
\bibitem [{\citenamefont {Drescher}\ \emph {et~al.}(2023)\citenamefont {Drescher}, \citenamefont {Vanderstraeten}, \citenamefont {Moessner},\ and\ \citenamefont {Pollmann}}]{Drescher2023}%
  \BibitemOpen
  \bibfield  {author} {\bibinfo {author} {\bibfnamefont {M.}~\bibnamefont {Drescher}}, \bibinfo {author} {\bibfnamefont {L.}~\bibnamefont {Vanderstraeten}}, \bibinfo {author} {\bibfnamefont {R.}~\bibnamefont {Moessner}},\ and\ \bibinfo {author} {\bibfnamefont {F.}~\bibnamefont {Pollmann}},\ }\bibfield  {title} {\bibinfo {title} {Dynamical signatures of symmetry-broken and liquid phases in an {$S=\frac{1}{2}$} {H}eisenberg antiferromagnet on the triangular lattice},\ }\href {https://doi.org/10.1103/PhysRevB.108.L220401} {\bibfield  {journal} {\bibinfo  {journal} {Phys. Rev. B}\ }\textbf {\bibinfo {volume} {108}},\ \bibinfo {pages} {L220401} (\bibinfo {year} {2023})}\BibitemShut {NoStop}%
\bibitem [{\citenamefont {Sherman}\ \emph {et~al.}(2023)\citenamefont {Sherman}, \citenamefont {Dupont},\ and\ \citenamefont {Moore}}]{sherman2023}%
  \BibitemOpen
  \bibfield  {author} {\bibinfo {author} {\bibfnamefont {N.~E.}\ \bibnamefont {Sherman}}, \bibinfo {author} {\bibfnamefont {M.}~\bibnamefont {Dupont}},\ and\ \bibinfo {author} {\bibfnamefont {J.~E.}\ \bibnamefont {Moore}},\ }\bibfield  {title} {\bibinfo {title} {Spectral function of the {$J_1$-$J_2$} {H}eisenberg model on the triangular lattice},\ }\href {https://doi.org/10.1103/PhysRevB.107.165146} {\bibfield  {journal} {\bibinfo  {journal} {Phys. Rev. B}\ }\textbf {\bibinfo {volume} {107}},\ \bibinfo {pages} {165146} (\bibinfo {year} {2023})}\BibitemShut {NoStop}%
\bibitem [{\citenamefont {Kovalska}\ \emph {et~al.}(2026)\citenamefont {Kovalska}, \citenamefont {Fontanella}, \citenamefont {Schneider}, \citenamefont {Tu},\ and\ \citenamefont {von Delft}}]{kovalska2026}%
  \BibitemOpen
  \bibfield  {author} {\bibinfo {author} {\bibfnamefont {O.}~\bibnamefont {Kovalska}}, \bibinfo {author} {\bibfnamefont {E.~P.}\ \bibnamefont {Fontanella}}, \bibinfo {author} {\bibfnamefont {B.}~\bibnamefont {Schneider}}, \bibinfo {author} {\bibfnamefont {H.-H.}\ \bibnamefont {Tu}},\ and\ \bibinfo {author} {\bibfnamefont {J.}~\bibnamefont {von Delft}},\ }\bibfield  {title} {\bibinfo {title} {Revisiting the {$J_1$-$J_2$} {H}eisenberg model on a triangular lattice: Quasidegenerate ground states and phase competition},\ }\href {https://doi.org/10.1103/cljk-jcq3} {\bibfield  {journal} {\bibinfo  {journal} {Phys. Rev. B}\ }\textbf {\bibinfo {volume} {114}},\ \bibinfo {pages} {225105} (\bibinfo {year} {2026})}\BibitemShut {NoStop}%
\bibitem [{\citenamefont {Dai}\ \emph {et~al.}(2021)\citenamefont {Dai}, \citenamefont {Zhang}, \citenamefont {Xie}, \citenamefont {Duan}, \citenamefont {Gao}, \citenamefont {Zhu}, \citenamefont {Feng}, \citenamefont {Tao}, \citenamefont {Huang}, \citenamefont {Cao}, \citenamefont {Podlesnyak}, \citenamefont {Granroth}, \citenamefont {Everett}, \citenamefont {Neuefeind}, \citenamefont {Voneshen}, \citenamefont {Wang}, \citenamefont {Tan}, \citenamefont {Morosan}, \citenamefont {Wang}, \citenamefont {Lin}, \citenamefont {Shu}, \citenamefont {Chen}, \citenamefont {Guo}, \citenamefont {Lu},\ and\ \citenamefont {Dai}}]{Dai2021}%
  \BibitemOpen
  \bibfield  {author} {\bibinfo {author} {\bibfnamefont {P.-L.}\ \bibnamefont {Dai}}, \bibinfo {author} {\bibfnamefont {G.}~\bibnamefont {Zhang}}, \bibinfo {author} {\bibfnamefont {Y.}~\bibnamefont {Xie}}, \bibinfo {author} {\bibfnamefont {C.}~\bibnamefont {Duan}}, \bibinfo {author} {\bibfnamefont {Y.}~\bibnamefont {Gao}}, \bibinfo {author} {\bibfnamefont {Z.}~\bibnamefont {Zhu}}, \bibinfo {author} {\bibfnamefont {E.}~\bibnamefont {Feng}}, \bibinfo {author} {\bibfnamefont {Z.}~\bibnamefont {Tao}}, \bibinfo {author} {\bibfnamefont {C.-L.}\ \bibnamefont {Huang}}, \bibinfo {author} {\bibfnamefont {H.}~\bibnamefont {Cao}}, \bibinfo {author} {\bibfnamefont {A.}~\bibnamefont {Podlesnyak}}, \bibinfo {author} {\bibfnamefont {G.~E.}\ \bibnamefont {Granroth}}, \bibinfo {author} {\bibfnamefont {M.~S.}\ \bibnamefont {Everett}}, \bibinfo {author} {\bibfnamefont {J.~C.}\ \bibnamefont {Neuefeind}}, \bibinfo {author} {\bibfnamefont {D.}~\bibnamefont {Voneshen}}, \bibinfo {author} {\bibfnamefont {S.}~\bibnamefont {Wang}},
  \bibinfo {author} {\bibfnamefont {G.}~\bibnamefont {Tan}}, \bibinfo {author} {\bibfnamefont {E.}~\bibnamefont {Morosan}}, \bibinfo {author} {\bibfnamefont {X.}~\bibnamefont {Wang}}, \bibinfo {author} {\bibfnamefont {H.-Q.}\ \bibnamefont {Lin}}, \bibinfo {author} {\bibfnamefont {L.}~\bibnamefont {Shu}}, \bibinfo {author} {\bibfnamefont {G.}~\bibnamefont {Chen}}, \bibinfo {author} {\bibfnamefont {Y.}~\bibnamefont {Guo}}, \bibinfo {author} {\bibfnamefont {X.}~\bibnamefont {Lu}},\ and\ \bibinfo {author} {\bibfnamefont {P.}~\bibnamefont {Dai}},\ }\bibfield  {title} {\bibinfo {title} {Spinon {F}ermi surface spin liquid in a triangular lattice antiferromagnet {${\mathrm{NaYbSe}}_{2}$}},\ }\href {https://doi.org/10.1103/PhysRevX.11.021044} {\bibfield  {journal} {\bibinfo  {journal} {Phys. Rev. X}\ }\textbf {\bibinfo {volume} {11}},\ \bibinfo {pages} {021044} (\bibinfo {year} {2021})}\BibitemShut {NoStop}%
\bibitem [{\citenamefont {Scheie}\ \emph {et~al.}(2024{\natexlab{a}})\citenamefont {Scheie}, \citenamefont {Ghioldi}, \citenamefont {Xing}, \citenamefont {Paddison}, \citenamefont {Sherman}, \citenamefont {Dupont}, \citenamefont {Sanjeewa}, \citenamefont {Lee}, \citenamefont {Woods}, \citenamefont {Abernathy}, \citenamefont {Pajerowski}, \citenamefont {Williams}, \citenamefont {Zhang}, \citenamefont {Manuel}, \citenamefont {Trumper}, \citenamefont {Pemmaraju}, \citenamefont {Sefat}, \citenamefont {Parker}, \citenamefont {Devereaux}, \citenamefont {Movshovich}, \citenamefont {Moore}, \citenamefont {Batista},\ and\ \citenamefont {Tennant}}]{scheie2023natphys}%
  \BibitemOpen
  \bibfield  {author} {\bibinfo {author} {\bibfnamefont {A.~O.}\ \bibnamefont {Scheie}}, \bibinfo {author} {\bibfnamefont {E.~A.}\ \bibnamefont {Ghioldi}}, \bibinfo {author} {\bibfnamefont {J.}~\bibnamefont {Xing}}, \bibinfo {author} {\bibfnamefont {J.~A.~M.}\ \bibnamefont {Paddison}}, \bibinfo {author} {\bibfnamefont {N.~E.}\ \bibnamefont {Sherman}}, \bibinfo {author} {\bibfnamefont {M.}~\bibnamefont {Dupont}}, \bibinfo {author} {\bibfnamefont {L.~D.}\ \bibnamefont {Sanjeewa}}, \bibinfo {author} {\bibfnamefont {S.}~\bibnamefont {Lee}}, \bibinfo {author} {\bibfnamefont {A.~J.}\ \bibnamefont {Woods}}, \bibinfo {author} {\bibfnamefont {D.}~\bibnamefont {Abernathy}}, \bibinfo {author} {\bibfnamefont {D.~M.}\ \bibnamefont {Pajerowski}}, \bibinfo {author} {\bibfnamefont {T.~J.}\ \bibnamefont {Williams}}, \bibinfo {author} {\bibfnamefont {S.-S.}\ \bibnamefont {Zhang}}, \bibinfo {author} {\bibfnamefont {L.~O.}\ \bibnamefont {Manuel}}, \bibinfo {author} {\bibfnamefont {A.~E.}\ \bibnamefont {Trumper}}, \bibinfo
  {author} {\bibfnamefont {C.~D.}\ \bibnamefont {Pemmaraju}}, \bibinfo {author} {\bibfnamefont {A.~S.}\ \bibnamefont {Sefat}}, \bibinfo {author} {\bibfnamefont {D.~S.}\ \bibnamefont {Parker}}, \bibinfo {author} {\bibfnamefont {T.~P.}\ \bibnamefont {Devereaux}}, \bibinfo {author} {\bibfnamefont {R.}~\bibnamefont {Movshovich}}, \bibinfo {author} {\bibfnamefont {J.~E.}\ \bibnamefont {Moore}}, \bibinfo {author} {\bibfnamefont {C.~D.}\ \bibnamefont {Batista}},\ and\ \bibinfo {author} {\bibfnamefont {D.~A.}\ \bibnamefont {Tennant}},\ }\bibfield  {title} {\bibinfo {title} {Proximate spin liquid and fractionalization in the triangular antiferromagnet {KYbSe$_2$}},\ }\href {https://doi.org/10.1038/s41567-023-02259-1} {\bibfield  {journal} {\bibinfo  {journal} {Nat. Phys.}\ }\textbf {\bibinfo {volume} {20}},\ \bibinfo {pages} {74} (\bibinfo {year} {2024}{\natexlab{a}})}\BibitemShut {NoStop}%
\bibitem [{\citenamefont {Scheie}\ \emph {et~al.}(2024{\natexlab{b}})\citenamefont {Scheie}, \citenamefont {Kamiya}, \citenamefont {Zhang}, \citenamefont {Lee}, \citenamefont {Woods}, \citenamefont {Ajeesh}, \citenamefont {Gonzalez}, \citenamefont {Bernu}, \citenamefont {Villanova}, \citenamefont {Xing}, \citenamefont {Huang}, \citenamefont {Zhang}, \citenamefont {Ma}, \citenamefont {Choi}, \citenamefont {Pajerowski}, \citenamefont {Zhou}, \citenamefont {Sefat}, \citenamefont {Okamoto}, \citenamefont {Berlijn}, \citenamefont {Messio}, \citenamefont {Movshovich}, \citenamefont {Batista},\ and\ \citenamefont {Tennant}}]{scheie2024prb}%
  \BibitemOpen
  \bibfield  {author} {\bibinfo {author} {\bibfnamefont {A.~O.}\ \bibnamefont {Scheie}}, \bibinfo {author} {\bibfnamefont {Y.}~\bibnamefont {Kamiya}}, \bibinfo {author} {\bibfnamefont {H.}~\bibnamefont {Zhang}}, \bibinfo {author} {\bibfnamefont {S.}~\bibnamefont {Lee}}, \bibinfo {author} {\bibfnamefont {A.~J.}\ \bibnamefont {Woods}}, \bibinfo {author} {\bibfnamefont {M.~O.}\ \bibnamefont {Ajeesh}}, \bibinfo {author} {\bibfnamefont {M.~G.}\ \bibnamefont {Gonzalez}}, \bibinfo {author} {\bibfnamefont {B.}~\bibnamefont {Bernu}}, \bibinfo {author} {\bibfnamefont {J.~W.}\ \bibnamefont {Villanova}}, \bibinfo {author} {\bibfnamefont {J.}~\bibnamefont {Xing}}, \bibinfo {author} {\bibfnamefont {Q.}~\bibnamefont {Huang}}, \bibinfo {author} {\bibfnamefont {Q.}~\bibnamefont {Zhang}}, \bibinfo {author} {\bibfnamefont {J.}~\bibnamefont {Ma}}, \bibinfo {author} {\bibfnamefont {E.~S.}\ \bibnamefont {Choi}}, \bibinfo {author} {\bibfnamefont {D.~M.}\ \bibnamefont {Pajerowski}}, \bibinfo {author} {\bibfnamefont {H.}~\bibnamefont
  {Zhou}}, \bibinfo {author} {\bibfnamefont {A.~S.}\ \bibnamefont {Sefat}}, \bibinfo {author} {\bibfnamefont {S.}~\bibnamefont {Okamoto}}, \bibinfo {author} {\bibfnamefont {T.}~\bibnamefont {Berlijn}}, \bibinfo {author} {\bibfnamefont {L.}~\bibnamefont {Messio}}, \bibinfo {author} {\bibfnamefont {R.}~\bibnamefont {Movshovich}}, \bibinfo {author} {\bibfnamefont {C.~D.}\ \bibnamefont {Batista}},\ and\ \bibinfo {author} {\bibfnamefont {D.~A.}\ \bibnamefont {Tennant}},\ }\bibfield  {title} {\bibinfo {title} {Nonlinear magnons and exchange {H}amiltonians of the delafossite proximate quantum spin liquid candidates {${\text{KYbSe}}_{2}$} and {${\text{NaYbSe}}_{2}$}},\ }\href {https://doi.org/10.1103/PhysRevB.109.014425} {\bibfield  {journal} {\bibinfo  {journal} {Phys. Rev. B}\ }\textbf {\bibinfo {volume} {109}},\ \bibinfo {pages} {014425} (\bibinfo {year} {2024}{\natexlab{b}})}\BibitemShut {NoStop}%
\bibitem [{\citenamefont {Wietek}\ \emph {et~al.}(2017)\citenamefont {Wietek}, \citenamefont {Schuler},\ and\ \citenamefont {Läuchli}}]{wietek2017tos}%
  \BibitemOpen
  \bibfield  {author} {\bibinfo {author} {\bibfnamefont {A.}~\bibnamefont {Wietek}}, \bibinfo {author} {\bibfnamefont {M.}~\bibnamefont {Schuler}},\ and\ \bibinfo {author} {\bibfnamefont {A.~M.}\ \bibnamefont {Läuchli}},\ }\href {https://arxiv.org/abs/1704.08622} {\bibinfo {title} {Studying continuous symmetry breaking using energy level spectroscopy}} (\bibinfo {year} {2017}),\ \Eprint {https://arxiv.org/abs/1704.08622} {arXiv:1704.08622 [cond-mat.str-el]} \BibitemShut {NoStop}%
\bibitem [{\citenamefont {Abrikosov}(1965)}]{abrikosov1965}%
  \BibitemOpen
  \bibfield  {author} {\bibinfo {author} {\bibfnamefont {A.~A.}\ \bibnamefont {Abrikosov}},\ }\bibfield  {title} {\bibinfo {title} {Electron scattering on magnetic impurities in metals and anomalous resistivity effects},\ }\href {https://doi.org/10.1103/PhysicsPhysiqueFizika.2.5} {\bibfield  {journal} {\bibinfo  {journal} {Phys. Phys. Fiz.}\ }\textbf {\bibinfo {volume} {2}},\ \bibinfo {pages} {5} (\bibinfo {year} {1965})}\BibitemShut {NoStop}%
\bibitem [{\citenamefont {Wen}(2002)}]{wen2002}%
  \BibitemOpen
  \bibfield  {author} {\bibinfo {author} {\bibfnamefont {X.-G.}\ \bibnamefont {Wen}},\ }\bibfield  {title} {\bibinfo {title} {Quantum orders and symmetric spin liquids},\ }\href {https://doi.org/10.1103/PhysRevB.65.165113} {\bibfield  {journal} {\bibinfo  {journal} {Phys. Rev. B}\ }\textbf {\bibinfo {volume} {65}},\ \bibinfo {pages} {165113} (\bibinfo {year} {2002})}\BibitemShut {NoStop}%
\bibitem [{\citenamefont {Iqbal}(2026)}]{iqbal2026b}%
  \BibitemOpen
  \bibfield  {author} {\bibinfo {author} {\bibfnamefont {Y.}~\bibnamefont {Iqbal}},\ }\href {https://arxiv.org/abs/2611.04608} {\bibinfo {title} {Spin-orbit-locked symmetry and the stability of the triangular {D}irac spin liquid in the ytterbium delafossites}} (\bibinfo {year} {2026}),\ \Eprint {https://arxiv.org/abs/2611.04608} {arXiv:2611.04608 [cond-mat.str-el]} \BibitemShut {NoStop}%
\bibitem [{\citenamefont {Bose}\ \emph {et~al.}(2025)\citenamefont {Bose}, \citenamefont {Hart}, \citenamefont {Sutcliffe},\ and\ \citenamefont {Paramekanti}}]{bose2025}%
  \BibitemOpen
  \bibfield  {author} {\bibinfo {author} {\bibfnamefont {A.}~\bibnamefont {Bose}}, \bibinfo {author} {\bibfnamefont {K.}~\bibnamefont {Hart}}, \bibinfo {author} {\bibfnamefont {R.}~\bibnamefont {Sutcliffe}},\ and\ \bibinfo {author} {\bibfnamefont {A.}~\bibnamefont {Paramekanti}},\ }\href {https://arxiv.org/abs/2503.09695} {\bibinfo {title} {Modified large-{$N$} approach to gapless spin liquids, magnetic orders, and dynamics: Application to triangular lattice antiferromagnets}} (\bibinfo {year} {2025}),\ \Eprint {https://arxiv.org/abs/2503.09695} {arXiv:2503.09695 [cond-mat.str-el]} \BibitemShut {NoStop}%
\end{thebibliography}%
\end{document}